\documentclass[journal]{IEEEtran}
\usepackage{amsmath,amssymb,graphicx,booktabs,physics,hyperref,cite}
\usepackage{multirow}
\usepackage{array,adjustbox,tikz,algorithm,algpseudocode}
\usetikzlibrary{positioning,arrows.meta}
\hypersetup{hidelinks}

\usepackage{pgfplots}
\pgfplotsset{compat=1.18}
\usepackage{booktabs}

\usepackage[colorinlistoftodos,prependcaption]{todonotes}
\usepackage{xcolor}
\usepackage{xargs}

\newcommandx{\yellownote}[2][1=]{\todo[inline,linecolor=yellow,backgroundcolor=yellow!25,bordercolor=yellow,#1]{#2}}

\title{Reducing Measurement Overhead for
Near-Term Quantum Error Correction Demonstrations}

\author{Pei-Hao Liou, Hsin-Yu Yao, and Ching-Yi Lai\thanks{P.-H. Liou and H.-Y. Yao are with the National Center for High-Performance Computing, National Institutes of Applied Research (NIAR), Hsinchu 300092, Taiwan. C.-Y. Lai is with the Institute of Communications Engineering, National Yang Ming Chiao Tung University, Hsinchu 30010, Taiwan, and the National Center for Excellence in Quantum Information Science and Engineering. 
Corresponding author: P.-H. Liou (peihao.liou@gmail.com).
}
}
\begin{document}
\maketitle

\begin{abstract}
Repeated syndrome measurements are essential to
fault-tolerant quantum error correction (QEC).
However, the relatively long measurement durations
on superconducting processors can lead to additional
error accumulation on data qubits.
This motivates the investigation of simplified QEC
circuits that retain repeated parity-check interactions
while omitting intermediate measurements and resets.
Under matched local Pauli noise, we show that this
circuit reduction preserves the terminal data-error
distribution and spatial fault-correction radius.
For repetition codes, we derive exact logical error
probabilities and demonstrate that terminal decoding
can outperform optimal decoding with intermediate
syndrome records when measurement-induced idle errors
are sufficiently large.
The circuit reduction also extends to individual
Pauli sectors of CSS codes.
To facilitate QEC experiments on cloud quantum
processors, we develop a QPU--HPC hybrid execution
framework and a layout optimization algorithm that
combines device calibration data with a geometric
penalty to avoid densely folded qubit chains.
Experiments on the Rigetti \texttt{Cepheus-1-108Q} processor
with a distance-nine repetition code achieve a
terminal logical bit-flip error rate of approximately
$10^{-5}$ after executing 144 controlled-Z gates
on 17 physical qubits.
Our results provide a methodology for near-term QEC
demonstrations with reduced measurement overhead
while preserving selected error-correction properties.
\end{abstract}


\section{Introduction}\label{sec:introduction}

Quantum error correction (QEC) protects logical information against physical errors by encoding it across multiple qubits and extracting error syndromes~\cite{Shor95,Shor96,Ter15}. When physical error rates are sufficiently low, increasing the code distance $d$ can suppress the logical error rate despite the increasing number of physical fault locations~\cite{DKL+02,FMM+12}. Experiments on superconducting processors have demonstrated logical error suppression through repeated syndrome extraction for repetition and surface codes~\cite{Kelly15,google21,google23,google25,PNH+25}.

Implementing repeated syndrome extraction on
commercial cloud quantum processors remains
challenging.
The availability of intermediate measurements,
active resets, and low-level control depends on
the backend and its programming
interface~\cite{KN25,AWSBraket}.
In particular, at the time of our experiments,
mid-circuit measurements were not supported
when accessing the Rigetti processor through
Amazon Braket.
These practical constraints motivate the question
of which error-correction properties can be
retained when intermediate measurements and
resets are omitted.

Beyond the limitations of cloud interfaces, reducing
the number of intermediate measurements has a physical
motivation.
On superconducting processors, measurements typically
take substantially longer than elementary gates.
During ancilla measurements and resets, data qubits
may accumulate additional errors due to relaxation,
dephasing, and measurement-induced disturbances.
For example, in the surface-code experiment of Google
Quantum AI~\cite{google23}, measurements and resets
take 500 and 160~ns, respectively, accounting for
approximately 72\% of the 921-ns syndrome extraction
cycle.
Dynamical decoupling is applied to data qubits during
these periods.
Similar disparities between two-qubit gate and readout
durations have been reported for IBM and Rigetti
processors~\cite{IBMReadout26,CSB+26}, as illustrated
in Table~\ref{tab:hardware_timing}.
Moreover, improvements in gate execution speed have
not necessarily been accompanied by proportional
reductions in readout duration.
For example, the transition from IBM Eagle to Heron processors reduced
median two-qubit gate durations from several hundred nanoseconds to
68--84~ns, while readout durations remained on the microsecond scale
(1.56~$\mu$s)~~\cite{AM25}.
Thus, even with faster gates, repeated syndrome
measurements can account for a substantial fraction
of the execution time of a QEC circuit.
This raises the question of whether the additional
syndrome information obtained from intermediate
measurements can compensate for the additional errors
accumulated on data qubits during these periods.

\begin{table}[t]
\centering
\caption{Representative two-qubit gate and readout durations reported in different superconducting processor experiments. Readout definitions and calibration periods may differ; the values are not intended as a standardized hardware comparison.}
\label{tab:hardware_timing}
\begin{tabular}{lrrr}\toprule
Processor & 2Q gate (ns) & Readout (ns) & Ratio\\\midrule
Google Sycamore~\cite{google23} & 34 & 500 & 14.7\\
Rigetti Ankaa-2~\cite{CSB+26} & 112--176 & 1284 & 7.3--11.5 \\
IBM Osaka~\cite{IBMReadout26} & 660 & 1400 & 2.1\\
IBM Algiers~\cite{IBMReadout26} & 370 & 910 & 2.5\\
IBM Mumbai~\cite{IBMReadout26} & 405 & 3513 & 8.7\\\bottomrule
\end{tabular}
\end{table}

Repeated syndrome measurements provide temporal information that helps distinguish data errors from measurement errors. However, acquiring this information incurs a physical cost. Recent studies have investigated the effects of measurement and reset latency on logical performance~\cite{GJC+25,HLH+26}. Here we examine whether the decoding gain from temporal syndrome information outweighs the additional data errors accumulated during its acquisition. For near-term demonstrations targeting selected error-correction properties rather than a full quantum memory, omitting intermediate measurements may reduce experimental complexity and, in appropriate noise regimes, improve terminal logical error protection.

A further challenge in cloud-based QEC experiments is the spatial heterogeneity of physical error rates. Standard characterization protocols~\cite{PRY+22,PYB+25,HNG+25}, including randomized benchmarking~\cite{KLR+08,MGE11,MGE12,HHB+24}, cross-entropy benchmarking~\cite{BIS+18,google19}, and quantum volume~\cite{CBS+19,BMB+22}, provide information about gate and circuit performance. QEC benchmarking frameworks~\cite{Woo20,CG24,SPG+26} enable comparisons across hardware topologies and noise models. However, cloud users typically rely on periodically updated calibration data, which do not fully characterize spatial and temporal error correlations.

Compilers use calibration data to optimize qubit allocation and routing~\cite{MBJ+19,TQ19,NSS+20,NT23,HEV+26}. Methods for mitigating crosstalk~\cite{MMM+20,DGL+20,XZZ21,OSV22,SLT+24,ZLM+26} may require additional characterization or device-level information unavailable through standard cloud interfaces. QEC-specific layout studies~\cite{AAG+17,SBB23,LVS+24,WHY+25,LLB+25,DMG+25} address architectural defects by adapting code embeddings and syndrome extraction circuits. Other considerations include connectivity and routing~\cite{SDT07,LPSB14}, syndrome extraction circuit design~\cite{LL23,LL25}, and code selection for different noise models~\cite{LLO26}.

In this work, we first investigate bit-flip repetition codes. A distance-$d$ repetition code can be implemented using a chain of $2d-1$ physical qubits, with two layers of CNOT gates per parity-check block. We retain repeated parity-check interactions while omitting intermediate measurements and resets, thereby retaining the entangling-gate workload without acquiring temporal syndrome records. We consider binary measurement outcomes, although analog readout information can further improve logical measurements~\cite{AMC+24}.

\begin{figure}[t]
\centering
\begin{tikzpicture}[
    x=0.95cm, y=0.95cm,
    every node/.style={font=\small}
]

\definecolor{datablue}{RGB}{91,148,196}
\definecolor{ancillaorange}{RGB}{218,170,87}
\definecolor{latticegray}{RGB}{220,222,224}
\definecolor{proximityred}{RGB}{211,111,111}

\tikzset{
    bgdot/.style={
        circle, fill=latticegray,
        minimum size=1.8mm, inner sep=0pt
    },
    dnode/.style={
        circle, fill=datablue, text=white,
        minimum size=4.5mm, inner sep=0pt
    },
    anode/.style={
        circle, fill=ancillaorange, text=white,
        minimum size=4.5mm, inner sep=0pt
    },
    chainedge/.style={
        draw=datablue, line width=1.5pt
    },
    proximity/.style={
        draw=proximityred, dashed, line width=1.2pt
    }
}

\begin{scope}

\foreach \x in {0,...,6}{
    \foreach \y in {-1,0,1}{
        \node[bgdot] at (\x,\y) {};
    }
}

\draw[chainedge] (0,0) -- (6,0);

\foreach \i in {1,...,7}{
    \pgfmathtruncatemacro{\x}{\i-1}
    \ifodd\i
        \node[dnode] at (\x,0) {\i};
    \else
        \node[anode] at (\x,0) {\i};
    \fi
}

\node at (3,-1.65) {(a) Straight chain};

\end{scope}

\begin{scope}[yshift=-3.8cm]

\foreach \x in {0,...,6}{
    \foreach \y in {-1,0,1}{
        \node[bgdot] at (\x,\y) {};
    }
}

\draw[chainedge]
    (2,1) -- (3,1) -- (4,1)
          -- (4,0) -- (3,0) -- (2,0)
          -- (2,-1);

\draw[proximity] (2,1) -- (2,0);
\draw[proximity] (3,1) -- (3,0);

\node[dnode] at (2,1)  {1};
\node[anode] at (3,1)  {2};
\node[dnode] at (4,1)  {3};
\node[anode] at (4,0)  {4};
\node[dnode] at (3,0)  {5};
\node[anode] at (2,0)  {6};
\node[dnode] at (2,-1) {7};

\node at (3,-1.65) {(b) Folded chain};

\end{scope}

\end{tikzpicture}
\caption{Two embeddings of a repetition-code chain
on a two-dimensional qubit lattice.
Blue and orange circles represent data and ancilla
qubits, respectively.
Red dashed lines indicate physical adjacency between
qubits that are nonconsecutive along the chain.}
\label{fig:chain_geometry}
\end{figure}
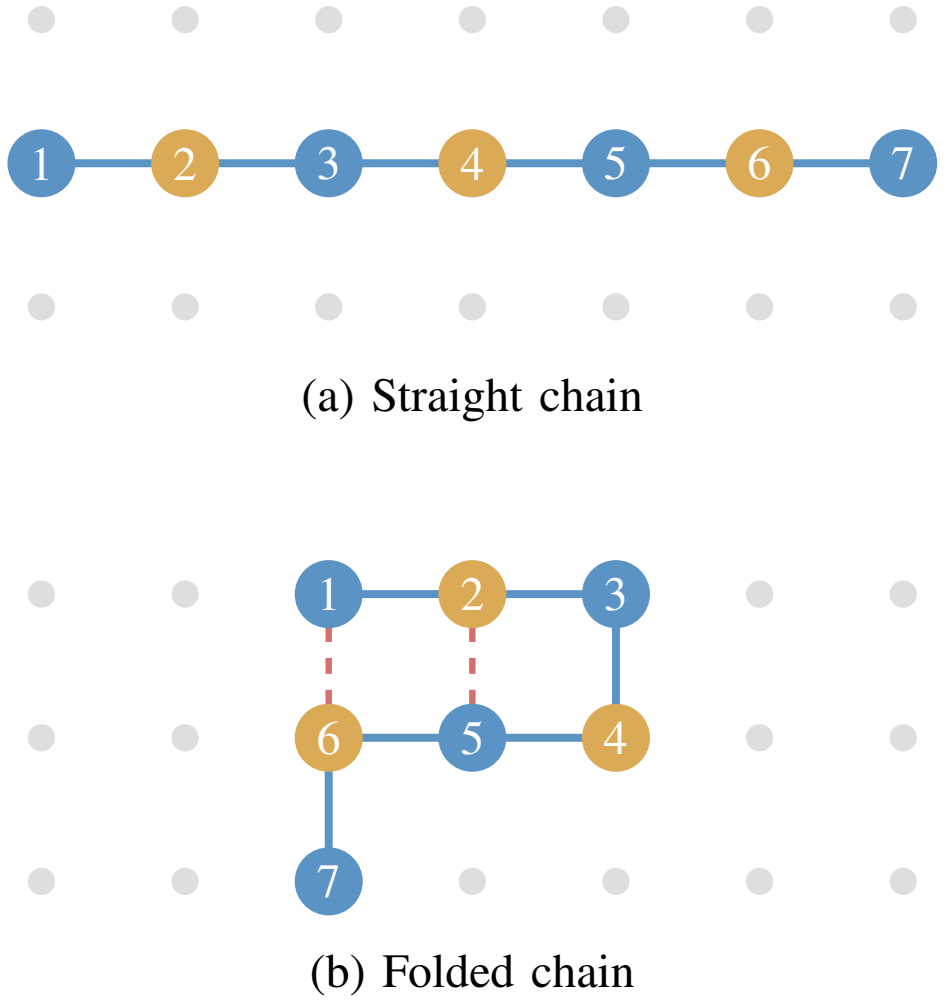

The repetition-code chain can be embedded in different regions of a two-dimensional qubit lattice. As illustrated in Fig.~\ref{fig:chain_geometry}, selecting qubits solely from individual calibration metrics may result in densely folded chains, where nonconsecutive qubits become physically adjacent. Such proximity may increase susceptibility to crosstalk and correlated errors. We therefore incorporate a geometric penalty into the layout search.

Under matched local Pauli noise, we show that omitting intermediate measurements and resets preserves the terminal data-error distribution and spatial fault-correction radius. We derive exact logical error probabilities for repetition codes and compare terminal decoding with optimal decoding using intermediate measurement records. We identify noise regimes in which the additional errors accumulated during measurement periods outweigh the decoding gain. 

To facilitate cloud-based experiments, we develop a QPU--HPC hybrid execution framework integrating calibration data collection, layout optimization, native circuit compilation, task batching, and measurement data processing. The layout search uses beam search with qubit and gate error metrics, fidelity degradation under simultaneous operations, and a geometric bending penalty. Parallelization reduces the search time for $d=9$ from approximately 4.5 minutes on a 16-core laptop to 39 seconds on a 112-core compute node.

We conduct experiments on the Rigetti \texttt{Cepheus-1-108Q} processor for repetition codes with $d\in\{3,5,7,9\}$. For $d=9$, we achieve a terminal logical bit-flip error rate of approximately $10^{-5}$ after executing a workload of 144 CZ gates on 17 physical qubits. Two distance-five layouts yield logical error rates of $6.79\times10^{-3}$ and $8.40\times10^{-4}$, illustrating the variation in logical performance across physical layouts. Our objective is to demonstrate selected error-correction properties under repeated noisy gate workloads, rather than to replace repeated syndrome extraction in full fault-tolerant quantum memories.

The source code and experimental data are available on GitHub~\cite{LY26github}.

This paper is organized as follows.
Section~\ref{sec:preliminaries} describes the
repetition-code circuits and their measurement records.
Section~\ref{sec:theory}
presents the terminal error analysis and the comparison
of different circuit configurations.
Section~\ref{sec:framework} presents the QPU--HPC
hybrid execution framework.
Section~\ref{sec:layout_search} describes the
qubit layout optimization algorithm and the
geometric bending penalty.
Section~\ref{sec:evaluation} presents the experimental
setup and results.
Section~\ref{sec:discussion} discusses the results
and concludes the paper.
The appendices provide additional layout analysis
across calibration snapshots, beam search runtime
benchmarks, and an inventory of the verified
experimental workloads.

\section{Circuit Constructions and Measurement Overhead}\label{sec:preliminaries}
\subsection{Repetition codes and syndrome records}\label{sec:repetition_code}
\begin{figure}[!t]
\centering\includegraphics[width=.5\textwidth]{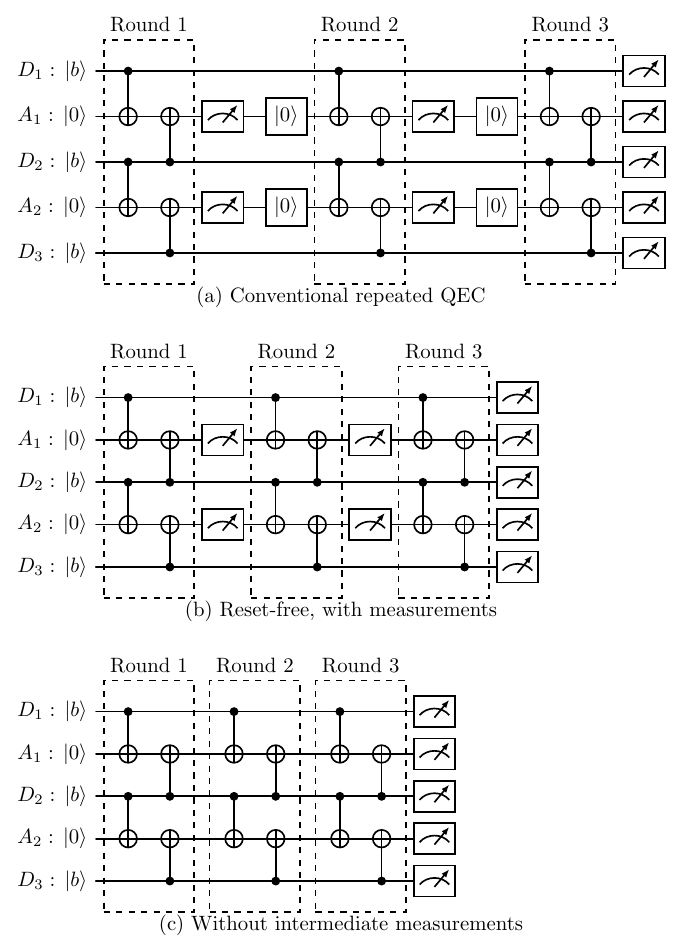}
\caption{Repetition-code circuits with identical data--ancilla interactions. (a) Conventional extraction with measurements and resets. (b) Measured reset-free extraction, retaining all ancilla outcomes. (c) No intermediate measurements or resets; only the terminal data outcomes enter the decoder. The final ancilla measurements are optional for (c) and are included in the experiments.}\label{fig:circuit}
\end{figure}

A bit-flip  repetition code of odd-distance $d$  has $d$ data qubits, $d-1$ adjacent $ZZ$ checks, and logical basis words $\ket{b}^{\otimes d}$ for $b\in\{0,1\}$. Let $H$ be the binary $(d-1)\times d$ check matrix. Each parity-extraction block consists of two parallel CNOT layers, with data controls and ancilla targets. Figure~\ref{fig:circuit} compares three variants for $d=3$, with $R=d$ rounds of parity-check blocks. All use the same interleaved chain $D_1,A_1,D_2,\ldots,A_{d-1},D_d$.

For $i=1,\ldots,d-1$ and $r=1,\ldots,R$,
let $\sigma_{i,r}$ denote the parity of data
qubits $D_i$ and $D_{i+1}$ in block $r$,
and let $m_{i,r}$ denote the measurement outcome
of ancilla $A_i$, if measured.

In Fig.~\ref{fig:circuit}\,(a), each ancilla
is initialized or reset to $\ket{0}$ before
each block. Under ideal operations,
$m_{i,r}=\sigma_{i,r}$, and the detector
outcomes are given by
$s_{i,r}=m_{i,r}\oplus m_{i,r-1}$
for $r=2,\ldots,R$.

In Fig.~\ref{fig:circuit}\,(b), ancillas retain
their post-measurement states between blocks.
Under ideal operations,
$\sigma_{i,r}=m_{i,r}\oplus m_{i,r-1}$,
where $m_{i,0}=0$.
Consequently, the detector outcomes are given by
$s_{i,r}=m_{i,r}\oplus m_{i,r-2}$
for $r=2,\ldots,R$~\cite{GJC+25,HLH+26}.
For both configurations, the boundary detectors
are constructed using the known initial data
parities and the terminal data-qubit measurement
outcomes.

In Fig.~\ref{fig:circuit}\,(c), all intermediate
measurements are omitted.
Under ideal operations, the terminal ancilla
outcome is $\bigoplus_{r=1}^{R}\sigma_{i,r}$,
from which the individual syndrome values
cannot in general be recovered.
The decoder considered in this work uses only
the terminal data-qubit measurement outcomes.

\subsection{Hardware Characteristics and Resource Comparison}

The Rigetti \texttt{Cepheus-1-108Q} processor
comprises 108 physical qubits arranged on a
$12\times9$ planar lattice.
Its native gate set consists of $R_X(\theta)$,
$R_Z(\phi)$, and CZ gates, where
$\theta\in\{\pm\pi/2,\pm\pi\}$ and
$\phi\in\mathbb{R}$~\cite{AWSBraket}.
Each CNOT is decomposed into a CZ gate
and single-qubit rotations on the target qubit.

The processor calibration data provide the relaxation
time $T_1$, coherence time $T_2$, readout fidelity
$f_{\rm RO}$, isolated single-qubit randomized
benchmarking (RB) fidelity $f_{\rm RB}$, simultaneous
randomized benchmarking (SRB) fidelity $f_{\rm SRB}$,
and two-qubit CZ fidelity $f_{\rm CZ}$.
These calibration metrics are used in the subsequent
noise analysis and physical layout selection.
Table~\ref{tab:calibration_summary} summarizes the
calibration metrics of the processor.
\begin{table}[htbp]
\centering
\caption{Summary of the calibration metrics of the
Rigetti \texttt{Cepheus-1-108Q} processor from a single
calibration snapshot.}
\label{tab:calibration_summary}
\begin{tabular}{lrr}
\toprule
Calibration metric & Mean & Median \\
\midrule
$T_1$ ($\mu$s)   & 27.08 & 26.69 \\
$T_2$ ($\mu$s)   &  9.95 &  9.21 \\
$f_{\rm RO}$ (\%)  & 95.28 & 96.80 \\
$f_{\rm RB}$ (\%)  & 97.39 & 99.83 \\
$f_{\rm SRB}$ (\%) & 97.24 & 99.67 \\
$f_{\rm CZ}$ (\%)  & 92.98 & 98.54 \\
\bottomrule
\end{tabular}
\end{table}

All three variants require $2d-1$ qubits and
$2R(d-1)$ CNOTs (one CZ per CNOT in the native
decomposition on the Rigetti
\texttt{Cepheus-1-108Q} processor).
All two-qubit gates act between neighboring
qubits along the chain.
Table~\ref{tab:resources} compares the resource
requirements of the three variants.
Compared with (a), (b) eliminates
$(R-1)(d-1)$ mid-circuit resets, while (c)
further eliminates $(R-1)(d-1)$ mid-circuit
measurements.
Without mid-circuit measurements, the number
of parity-check blocks determines the exposure
to noisy gate operations rather than the number
of error-correction cycles.
In particular, the ideal unitary of a single
parity-check block squares to the identity,
and repeating the block does not implement
active error correction.

\begin{table}[!t]
\caption{Resource counts for $R\ge1$. The exposure assumes parallel ancilla measurements of duration $\tau_m$ with all data qubits waiting.}\label{tab:resources}
\centering\begin{tabular}{lccc}\toprule
 & (a) & (b) & (c)\\\midrule
Qubits & $2d-1$ & $2d-1$ & $2d-1$\\
CZ gates & $2R(d-1)$&$2R(d-1)$&$2R(d-1)$\\
Data readout& $d$&$d$&$d$\\
\hline
Ancilla readouts & $R(d-1)$ & $R(d-1)$ & $d-1$\\
\begin{tabular}[c]{@{}l@{}}
Mid-circuit\\
measurements
\end{tabular}
& $(R-1)(d-1)$ & $(R-1)(d-1)$ & $0$\\
\hline
Mid-circuit resets & $(R-1)(d-1)$ & $0$ & $0$\\
Measurement stages & $R-1$ & $R-1$ & $0$\\
$\mathcal{T}_I$ & $d(R-1)\tau_m$ & $d(R-1)\tau_m$ & $0$\\
Temporal record & full & full & no\\
Decoder & spacetime & spacetime & spatial\\\bottomrule
\end{tabular}
\end{table}

Assume that all ancilla measurements within each round
are performed in parallel with a duration $\tau_m$,
during which the $d$ data qubits remain idle.
The aggregate measurement-induced idle time over
$R-1$ intermediate measurement stages is
\begin{align}
 \mathcal{T}_I =&\ d(R-1)\tau_m.
 \label{eq:idle_exposure_uniform}
\end{align}
Circuit (a) may incur further waiting time due to resets, whereas circuit (b) retains only the measurement stages. Circuit (c) eliminates both intermediate operations and hence this additional exposure. Other idle periods associated with gate scheduling may remain. For $R=d$, the aggregate exposure scales as $O(d^2\tau_m)$ for repetition codes and $O(d^3\tau_m)$ for rotated surface codes with $d^2$ data qubits, assuming the same measurement schedule. These are qubit-time costs, not logical error rate scalings.

\section{Analysis of Terminal Logical Bit-Flip Protection}
\label{sec:theory}

\subsection{Error Propagation and Correction Radius}

Let $d\ge 3$ be odd and let $H$ be the
$(d-1)\times d$ binary parity-check matrix
of the repetition code, with ones in columns
$i$ and $i+1$ of row $i$ and zeros elsewhere.
The ideal parity-check block implements
the unitary $U_H$ defined by
\begin{align}
 U_H\ket{x}_D\ket{a}_A
 =&\ \ket{x}_D\ket{a\oplus Hx}_A,
 \label{eq:parityunitary}
\end{align}
where $x\in\{0,1\}^d$ and
$a\in\{0,1\}^{d-1}$ denote the data and
ancilla bit strings, respectively.

The circuit in Fig.~\ref{fig:circuit}\,(c)
is initialized to
$\ket{b}^{\otimes d}\ket{0}^{\otimes(d-1)}$
for $b\in\{0,1\}$, followed by $R$ applications
of $U_H$ and terminal measurements.
Let $y\in\{0,1\}^d$ denote the terminal
data-qubit measurement outcomes.
The logical bit is decoded by majority voting as
\begin{align}
 \hat b=&\ \mathbf{1}\{\operatorname{wt}(y)
 \ge (d+1)/2\},
 \label{eq:majority}
\end{align}
where $\operatorname{wt}(y)$ denotes the Hamming
weight of $y$ and $\mathbf{1}\{\cdot\}$ is the
indicator function.
Under symmetric Pauli and readout noise,
the logical error probability
$P_L=\Pr(\hat b\ne b\mid b)$ is independent
of $b$.
In our experiments, we initialize the logical
bit to $b=0$.

Since we consider logical bit-flip errors,
it suffices to track the bit-flip components
($X$ or $Y$) of Pauli errors on the data qubits.
In the native implementation,
$\mathrm{CX}_{D\to A}=H_A\mathrm{CZ}_{D,A}H_A$.
Ancilla errors can propagate $Z$ errors to
the data qubits through CZ gates, but these
errors do not affect computational-basis
measurement outcomes.
The bit-flip components of Pauli errors
on the data qubits remain unchanged under
propagation through subsequent ideal gates.

The terminal data string is therefore
$y=b\mathbf{1}_d\oplus e$, where $\mathbf{1}_d$ is the all-one vector and $e$
is the modulo-two sum of the bit-flip components
of all data faults, including preparation
and readout faults.
Under matched joint distributions of the data bit-flip components at common fault locations,
the three circuit variants yield identical
terminal data distributions if ancilla
measurements and resets introduce no
additional data errors.

Since each gate acts on at most one data
qubit, each local fault affects at most one
data bit in the terminal measurement outcomes.
Thus, majority voting in \eqref{eq:majority}
corrects any pattern of at most
$t=(d-1)/2$ such faults.

\subsection{Logical Error Probability}
\label{sec:exact_ler}

We consider independent local noise consisting
of uniform two-qubit depolarizing errors with
total nonidentity probability $p_g$ after each
CZ gate and symmetric data readout errors with
probability $p_m$.
Since eight of the 15 nonidentity two-qubit
Pauli operators have an $X$ or $Y$ component
on the data qubit, the corresponding bit-flip
probability is $\beta_g=8p_g/15$.

Each of the two boundary data qubits participates
in one CZ gate per block, whereas each of the
$d-2$ interior data qubits participates in two
CZ gates per block.
After $R$ blocks, the probability generating
functions of the number of bit-flip faults,
including readout faults, on a boundary and
an interior data qubit are given by
\begin{align*}
 F_b(z)=&\ (1-p_m+p_mz)
 (1-\beta_g+\beta_gz)^R,
 \\
 F_i(z)=&\ (1-p_m+p_mz)
 (1-\beta_g+\beta_gz)^{2R},
\end{align*}
respectively.
Since a terminal bit-flip error occurs if and
only if the number of bit-flip faults is odd,
its probability is the sum of the coefficients
of the odd-degree terms in the corresponding
generating function.
For a probability generating function $F(z)$,
$F(1)=1$ is the total probability, whereas
$F(-1)$ is the difference between the
probabilities of an even and an odd number
of faults.
Thus, the terminal bit-flip probabilities
of boundary and interior data qubits are
\begin{align}
 q_b
 =&\ \frac{F_b(1)-F_b(-1)}{2}\nonumber\\
 =&\ \frac{1-(1-2p_m)(1-2\beta_g)^R}{2},
 \label{eq:qb}\\
 q_i
 =&\ \frac{F_i(1)-F_i(-1)}{2}\nonumber\\
 =&\ \frac{1-(1-2p_m)(1-2\beta_g)^{2R}}{2}.
 \label{eq:qi}
\end{align}

Under the independent local noise model,
the terminal bit-flip errors on distinct
data qubits are independent.
Hence, the probability generating function
of the terminal error weight is
\begin{align*}
 W_d(z)=&\ (1-q_b+q_bz)^2
 (1-q_i+q_iz)^{d-2}.
\end{align*}
The logical error probability under majority
voting is given by
\begin{align}
 P_L
 =&\ \sum_{w=(d+1)/2}^{d}[z^w]W_d(z)
  \label{eq:exact_ler}\\
 =&\ \sum_{\substack{0\le j\le 2,\;0\le k\le d-2\\
 j+k\ge(d+1)/2}}
 \binom{2}{j}\binom{d-2}{k}\nonumber\\
 &\ \cdot q_b^j(1-q_b)^{2-j}
 q_i^k(1-q_i)^{d-2-k},
 \nonumber
\end{align}
where $[z^w]W_d(z)$ denotes the coefficient
of $z^w$ in $W_d(z)$.
For example, when $d=3$, we have
$P_L=q_b^2+2q_bq_i-2q_b^2q_i$.

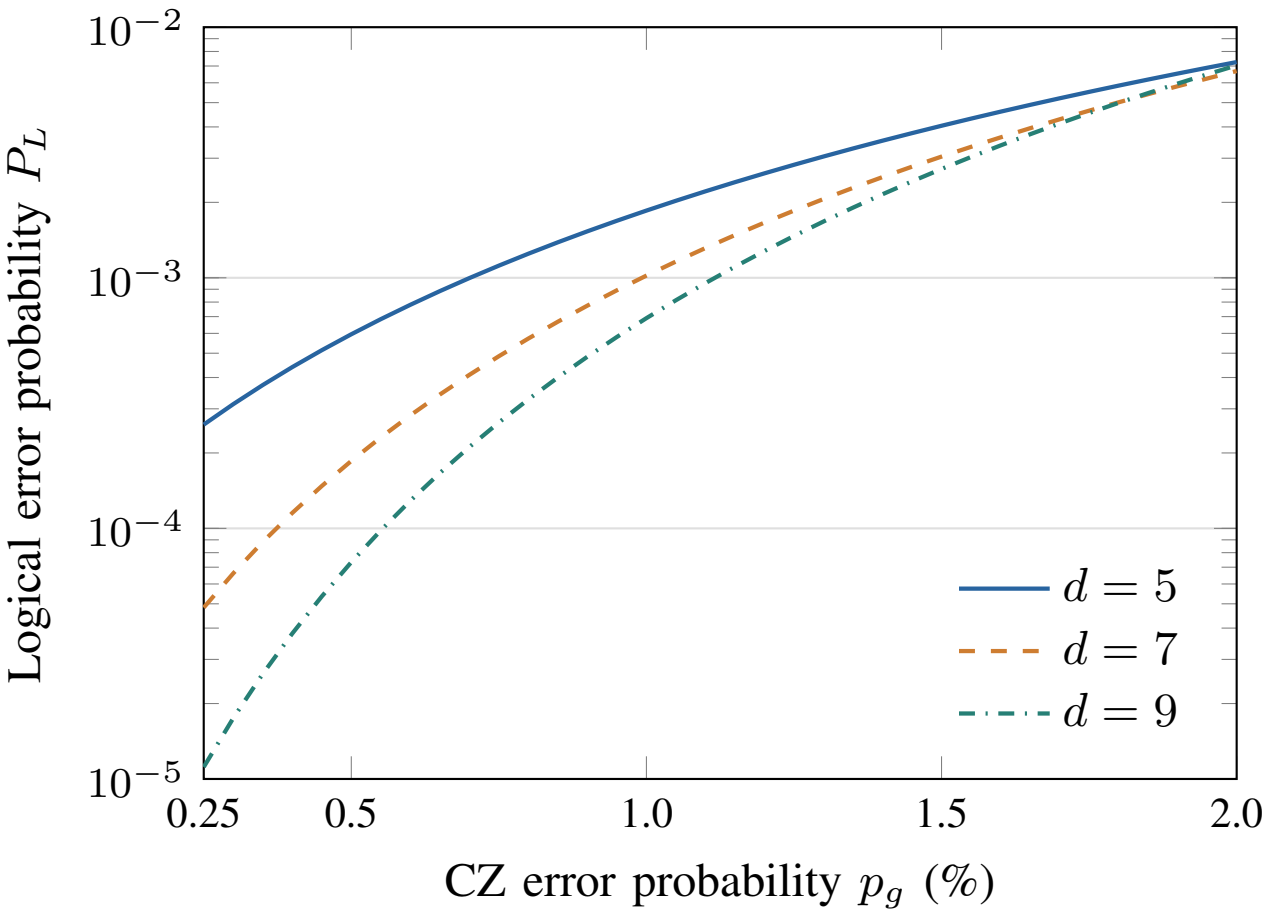
\begin{figure}[htbp]
\centering
\begin{tikzpicture}
\definecolor{lerblue}{RGB}{40,100,160}
\definecolor{lerorange}{RGB}{206,125,49}
\definecolor{lergreen}{RGB}{38,127,117}
\pgfplotstableread{
pg d5 d7 d9
0.25 2.59469705e-04 4.82931746e-05 1.11572500e-05
0.30 3.13124442e-04 6.61438469e-05 1.74869084e-05
0.35 3.73249716e-04 8.82755396e-05 2.62619288e-05
0.40 4.40123667e-04 1.15233372e-04 3.80574154e-05
0.45 5.14012180e-04 1.47573040e-04 5.35056101e-05
0.50 5.95169198e-04 1.85857895e-04 7.32922844e-05
0.55 6.83837039e-04 2.30656246e-04 9.81526854e-05
0.60 7.80246699e-04 2.82538878e-04 1.28867146e-04
0.65 8.84618156e-04 3.42076763e-04 1.66256456e-04
0.70 9.97160657e-04 4.09838958e-04 2.11177073e-04
0.75 1.11807301e-03 4.86390686e-04 2.64516253e-04
0.80 1.24754386e-03 5.72291579e-04 3.27187152e-04
0.85 1.38575197e-03 6.68094074e-04 4.00123969e-04
0.90 1.53286648e-03 7.74341962e-04 4.84277147e-04
0.95 1.68904716e-03 8.91569070e-04 5.80608708e-04
1.00 1.85444470e-03 1.02029808e-03 6.90087708e-04
1.05 2.02920094e-03 1.16103945e-03 8.13685885e-04
1.10 2.21344909e-03 1.31429050e-03 9.52373479e-04
1.15 2.40731403e-03 1.48053451e-03 1.10711527e-03
1.20 2.61091248e-03 1.66024003e-03 1.27886682e-03
1.25 2.82435327e-03 1.85386020e-03 1.46857096e-03
1.30 3.04773755e-03 2.06183221e-03 1.67715452e-03
1.35 3.28115902e-03 2.28457679e-03 1.90552520e-03
1.40 3.52470412e-03 2.52249783e-03 2.15456887e-03
1.45 3.77845226e-03 2.77598204e-03 2.42514688e-03
1.50 4.04247603e-03 3.04539867e-03 2.71809376e-03
1.55 4.31684138e-03 3.33109932e-03 3.03421509e-03
1.60 4.60160782e-03 3.63341779e-03 3.37428563e-03
1.65 4.89682861e-03 3.95266996e-03 3.73904756e-03
1.70 5.20255098e-03 4.28915379e-03 4.12920910e-03
1.75 5.51881624e-03 4.64314925e-03 4.54544316e-03
1.80 5.84566004e-03 5.01491843e-03 4.98838631e-03
1.85 6.18311248e-03 5.40470557e-03 5.45863785e-03
1.90 6.53119832e-03 5.81273719e-03 5.95675912e-03
1.95 6.88993713e-03 6.23922223e-03 6.48327292e-03
2.00 7.25934345e-03 6.68435224e-03 7.03866315e-03
}\terminalLerTable
\begin{semilogyaxis}[
 width=0.95\columnwidth,
 height=0.74\columnwidth,
 xmin=0.25, xmax=2,
 ymin=1e-5, ymax=1e-2,
 xtick={0.25,0.5,1,1.5,2},
 xticklabels={0.25,0.5,1.0,1.5,2.0},
 ytick={1e-5,1e-4,1e-3,1e-2},
 xlabel={CZ error probability $p_g$ (\%)},
 ylabel={Logical error probability $P_L$},
 label style={font=\small},
 tick label style={font=\footnotesize},
 tick align=inside,
 ymajorgrids=true,
 major grid style={gray!25},
 legend style={
  at={(0.97,0.03)},anchor=south east,
  draw=none,fill=none,font=\small
 },
 legend cell align=left,
 no markers,
]
\addplot[lerblue,solid,thick]
 table[x=pg,y=d5] {\terminalLerTable};
\addlegendentry{$d=5$}
\addplot[lerorange,dashed,thick]
 table[x=pg,y=d7] {\terminalLerTable};
\addlegendentry{$d=7$}
\addplot[lergreen,dashdotted,thick]
 table[x=pg,y=d9] {\terminalLerTable};
\addlegendentry{$d=9$}
\end{semilogyaxis}
\end{tikzpicture}
\caption{Logical error probabilities under
majority voting for $d=5,7,9$, with $R=d$
and $p_m=2\%$.}
\label{fig:terminal_ler_comparison}
\end{figure}

In our experiments, we set $R=d$, so that
both the spatial redundancy and the number
of CZ gates increase with the code distance.
Figure~\ref{fig:terminal_ler_comparison}
shows the logical error probabilities
calculated using \eqref{eq:exact_ler}
for $d=5,7,9$.
At low CZ error probabilities, increasing
the code distance reduces the logical error
probability despite the additional noisy
gate operations.
For example, at $p_g=0.25\%$ and $p_m=2\%$,
increasing $d$ from 5 to 9 reduces $P_L$
from $2.59\times10^{-4}$ to $1.12\times10^{-5}$.

\subsection{Tradeoff Between Syndrome Information and Measurement-Induced Idle Errors}
\label{sec:temporal}

Mid-circuit measurements provide additional
syndrome information for decoding but may
introduce additional data errors during
the measurement periods.
To examine this tradeoff, we compare
circuits (b) and (c) in Fig.~\ref{fig:circuit}
under the same noise model for CZ gates and
terminal data readout.

For circuit (b), we consider symmetric
ancilla readout errors with probability
$p_m$ that affect the recorded outcomes
but not the post-measurement ancilla
states~\cite{GJC+25}.
We also assume that each of the $R-1$
nonfinal ancilla measurement periods
introduces an independent bit-flip error
on each data qubit with probability $p_I$.
Circuit (c) has no such measurement periods,
and its decoder uses only the terminal
data measurement outcomes.

Under the independent bit-flip model,
the probability of an odd number of idle faults
on a data qubit over the $R-1$ measurement
periods is
\begin{align}
 q_I =&\ \frac{1-(1-2p_I)^{R-1}}{2}.
 \label{eq:accumulated_idle}
\end{align}
Including the accumulated idle errors, the terminal
bit-flip probabilities for circuit (b) become
\begin{align}
 q_b^{(b)}
 =&\ \frac{1-(1-2p_m)(1-2\beta_g)^R
 (1-2p_I)^{R-1}}{2},
 \label{eq:qb_idle}\\
 q_i^{(b)}
 =&\ \frac{1-(1-2p_m)(1-2\beta_g)^{2R}
 (1-2p_I)^{R-1}}{2}.
 \label{eq:qi_idle}
\end{align}
The corresponding probabilities for circuit (c)
are given by \eqref{eq:qb} and \eqref{eq:qi}.
Thus, for circuit (b) to achieve a lower logical
error probability, the decoding gain from the
additional syndrome information must outweigh
the effect of the additional data-qubit errors.

For circuit (b), let
$z\in\{0,1\}^{d+R(d-1)}$ denote the vector
of terminal data and all ancilla measurement
outcomes, and let $z_b$ denote its error-free
value for logical input $b$.
At fault location $\ell$, an error $e_\ell$
(including the identity) occurs with probability
$p_\ell(e_\ell)$ and induces a binary vector
$\Delta_\ell(e_\ell)$ of measurement outcome flips,
determined by propagating the error through the circuit.
Under independent noise, the conditional probability
of observing $z$ given logical input $b$ is
\begin{align}
 P_b(z)
 =&\ \sum_{\substack{(e_1,\ldots,e_N):\\
 z_b\oplus\bigoplus_{\ell=1}^{N}\Delta_\ell(e_\ell)=z}}
 \prod_{\ell=1}^{N}p_\ell(e_\ell),
 \label{eq:prob_recursion}
\end{align}
where $N$ is the total number of fault locations.
For equiprobable logical inputs, the logical
error probability under maximum a posteriori
(MAP) decoding is
\begin{align}
 P_{\rm MAP}
 =&\ \frac12\sum_z\min\{P_0(z),P_1(z)\}.
 \label{eq:maprisk}
\end{align}

\begin{table}[t]
\centering
\caption{Logical error probabilities of circuits (b)
and (c) for $R=d$, $p_g=0.25\%$, and $p_m=2\%$.
The uncertainties indicate one standard error
of the importance sampling estimates.}
\label{tab:idle_error_comparison}
\small
\begin{tabular}{ccrr}
\toprule
$d$ & $p_I$ (\%) & Circuit (b): MAP & Circuit (c): MV\\
\midrule
\multirow{3}{*}{3}
 & 0.00 & $1.7781\times10^{-3}$
 & \multirow{3}{*}{$1.8533\times10^{-3}$}\\
 & 0.10 & $2.0560\times10^{-3}$ & \\
 & 0.20 & $2.3460\times10^{-3}$ & \\
\midrule
\multirow{3}{*}{5}
 & 0.20 & $(2.450\pm0.080)\times10^{-4}$
 & \multirow{3}{*}{$2.595\times10^{-4}$}\\
 & 0.25 & $(2.533\pm0.084)\times10^{-4}$ & \\
 & 0.30 & $(2.994\pm0.100)\times10^{-4}$ & \\
\midrule
\multirow{3}{*}{7}
 & 0.40 & $(4.125\pm0.350)\times10^{-5}$
 & \multirow{3}{*}{$4.829\times10^{-5}$}\\
 & 0.50 & $(4.535\pm0.310)\times10^{-5}$ & \\
 & 0.60 & $(5.674\pm0.380)\times10^{-5}$ & \\
\midrule
\multirow{3}{*}{9}
 & 0.60 & $(0.792\pm0.110)\times10^{-5}$
 & \multirow{3}{*}{$1.116\times10^{-5}$}\\
 & 0.75 & $(1.074\pm0.096)\times10^{-5}$ & \\
 & 0.90 & $(1.657\pm0.140)\times10^{-5}$ & \\
\bottomrule
\end{tabular}
\end{table}

Table~\ref{tab:idle_error_comparison} compares
the logical error probabilities of circuits (b)
and (c) for $d=3,5,7,9$, with $R=d$,
$p_g=0.25\%$, and $p_m=2\%$.
For circuit (b), we evaluate the MAP logical error
probability in \eqref{eq:maprisk} using exact
probability calculations for $d=3$ and stratified
importance sampling for larger code distances.
For circuit (c), we evaluate the logical error
probability under majority voting (MV) directly
using \eqref{eq:exact_ler}.

In the absence of measurement-induced idle errors,
circuit (b) benefits from the additional syndrome
information.
As $p_I$ increases, however, the errors accumulated
on data qubits during intermediate measurements
can outweigh this decoding advantage.
For $d=3,5,7,9$, circuit (c) achieves lower logical
error probabilities than circuit (b) at
$p_I=0.1\%,0.3\%,0.6\%,0.9\%$, respectively.
The numerical results suggest that the crossover
idle error probability increases with the code
distance, but remains below $1\%$ for all the
code distances considered.
Since MAP decoding minimizes the logical error
probability under the specified noise model,
the advantage of circuit (c) cannot be attributed
to a suboptimal decoder for circuit (b).

To relate these results to current superconducting
quantum processors, we estimate the idle error
probabilities from the measurement durations and
qubit coherence times.
Under a Pauli-twirled model of relaxation and
dephasing, the effective bit-flip and phase-flip
probabilities accumulated over a measurement period
of duration $\tau_m$ are
\begin{align}
 p_I^{(X)}
 =&\ \frac{1-e^{-\tau_m/T_1}}{2},
 \label{eq:idle_bitflip}\\
 p_I^{(Z)}
 =&\ \frac{1-e^{-\tau_m/T_2}}{2},
 \label{eq:idle_phaseflip}
\end{align}
respectively.
For the Rigetti \texttt{Cepheus-1-108Q} processor used in
our experiments, a device-wide calibration snapshot
gives median coherence times of $T_1=26.69~\mu$s
and $T_2=9.21~\mu$s.
Assuming a measurement duration of $1~\mu$s,
the corresponding effective bit-flip and phase-flip
probabilities are $1.84\%$ and $5.14\%$, respectively.
For comparison, the Rigetti Ankaa-2
experiment~\cite{CSB+26} reported a measurement
layer of approximately 948~ns followed by a
336-ns ring-down period, with a typical
relaxation time of $T_1\approx 15~\mu$s
(Supplementary Note~6).
The corresponding effective bit-flip probability
is $4.10\%$.

Although these estimates are not direct measurements
of idle error probabilities, they indicate that
measurement-induced errors can reach the regime
in which circuit (c) provides better logical error
protection despite the absence of temporal syndrome
information.
The actual idle errors depend on circuit scheduling,
dynamical decoupling, and measurement-induced
disturbances.

These results demonstrate that omitting intermediate
measurements can both reduce experimental complexity
and improve terminal logical error protection in
appropriate noise regimes.

\section{Experimental Workflow and Implementation}
\label{sec:framework}

\begin{figure}[htbp]
    \centering
    \begin{adjustbox}{max width=0.95\linewidth}
    \begin{tikzpicture}[
        node distance=0.7cm,
        classical/.style={
            rectangle, draw, rounded corners,
            minimum width=6.8cm,
            minimum height=0.9cm,
            align=center, fill=blue!5
        },
        quantum/.style={
            classical, fill=orange!10
        },
        arrow/.style={thick, ->, >=Stealth}
    ]

    \node (phase1) [classical]
        {\textbf{Circuit Generation}\\
         Code distance and circuit schedule};

    \node (phase2) [classical, below=of phase1]
        {\textbf{Physical Layout Selection and Compilation}\\
         Calibration data and qubit connectivity};

    \node (phase3) [quantum, below=of phase2]
        {\textbf{Hardware Execution}\\
         Cloud QPU};

    \node (phase4) [classical, below=of phase3]
        {\textbf{Measurement Data Processing}\\
         Spatial decoding and LER estimation};

    \draw [arrow] (phase1) -- (phase2);
    \draw [arrow] (phase2) -- (phase3);
    \draw [arrow] (phase3) -- (phase4);

    \end{tikzpicture}
    \end{adjustbox}
    \caption{Experimental workflow for circuit
    compilation, cloud QPU execution, and logical
    error rate estimation.}
    \label{fig:unified_workflow}
\end{figure}
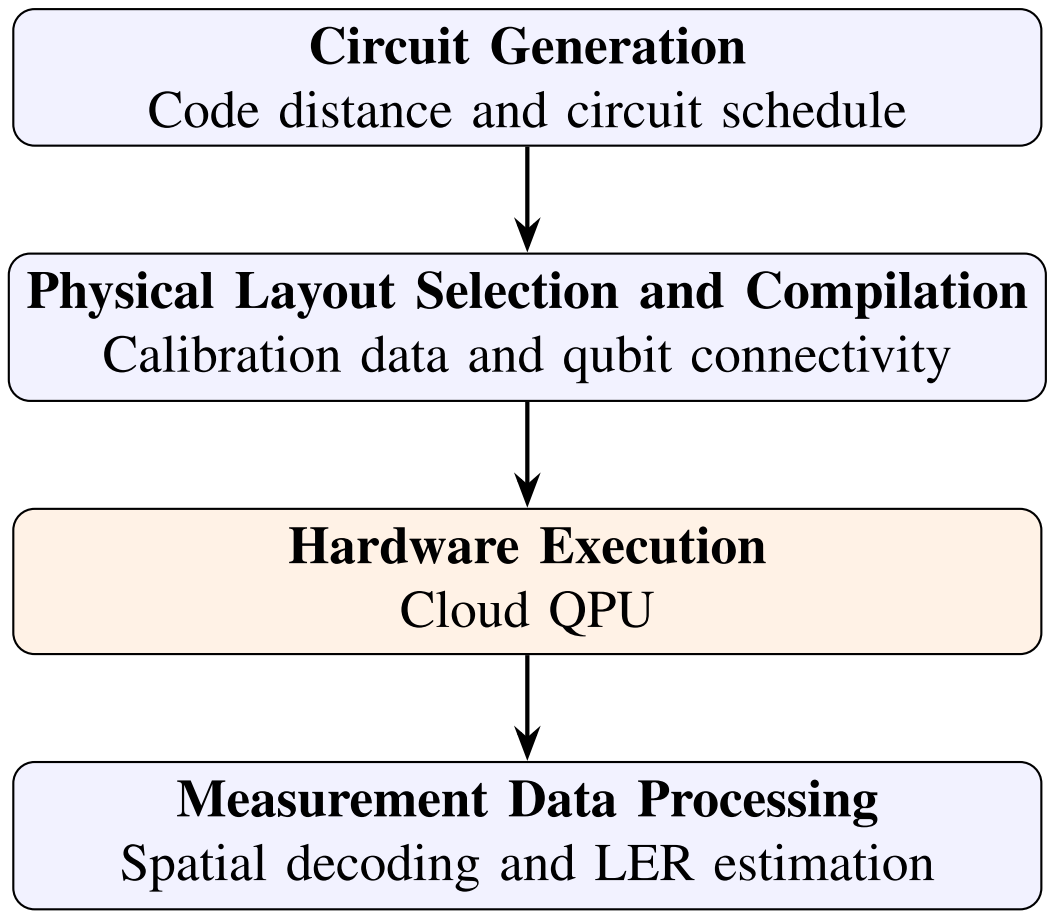

Figure~\ref{fig:unified_workflow} illustrates the
experimental workflow, which consists of circuit
generation, physical layout selection and compilation,
hardware execution, and measurement data processing.
Given the code distance $d$ and the number of
parity-check blocks $R$, the circuit generator
constructs the corresponding repetition-code circuit.

Physical layout selection is particularly important
because gate and readout error rates vary across
the processor.
Using the calibration data and physical coupling
graph provided by the cloud backend, we search
for physical qubit chains with favorable error
characteristics.
Candidate layouts are evaluated in parallel on
an HPC cluster.
The layout optimization algorithm is described
in Section~\ref{sec:layout_search}.
For a selected layout, each CNOT is decomposed
into native single-qubit rotations and a CZ gate
on the specified physical qubit pair.
The resulting circuit is submitted in a verbatim
block to preserve the intended physical placement
and gate workload.
The returned compiled Quil is examined to verify
the physical qubit mapping and gate inventory.

In our implementation, circuits are generated using
Stim~\cite{Gidney21} on the local host, and physical
layout optimization is performed on the HPC cluster.
The compiled circuits are executed on the Rigetti
\texttt{Cepheus-1-108Q} processor via Amazon Braket, with
the requested shots divided into batches where necessary.
The returned measurement outcomes are mapped to the
data-qubit register and decoded using
PyMatching~\cite{higgott21}, which reduces to majority
voting for the terminal-only repetition-code circuits
considered here.
Calibration snapshots, compiled circuits, and raw
measurement outcomes are retained for subsequent analysis.

\section{Heuristic Qubit Layout Optimization}
\label{sec:layout_search}

The selection of physical qubits and couplers is
important for reducing errors in repeated parity-check
circuits, since gate fidelities, readout fidelities,
and coherence times vary across a quantum processor.
In this section, we formulate the layout selection
problem as a constrained optimization problem and
introduce a cost function based on calibration metrics
and the geometry of the physical layout.
A beam search algorithm is employed to find
low-cost physical layouts.

\subsection{Problem Formulation and Cost Function}
\label{sec:problem_formulation}

\begin{figure*}[!t]
\centering
\includegraphics[width=.47\textwidth]{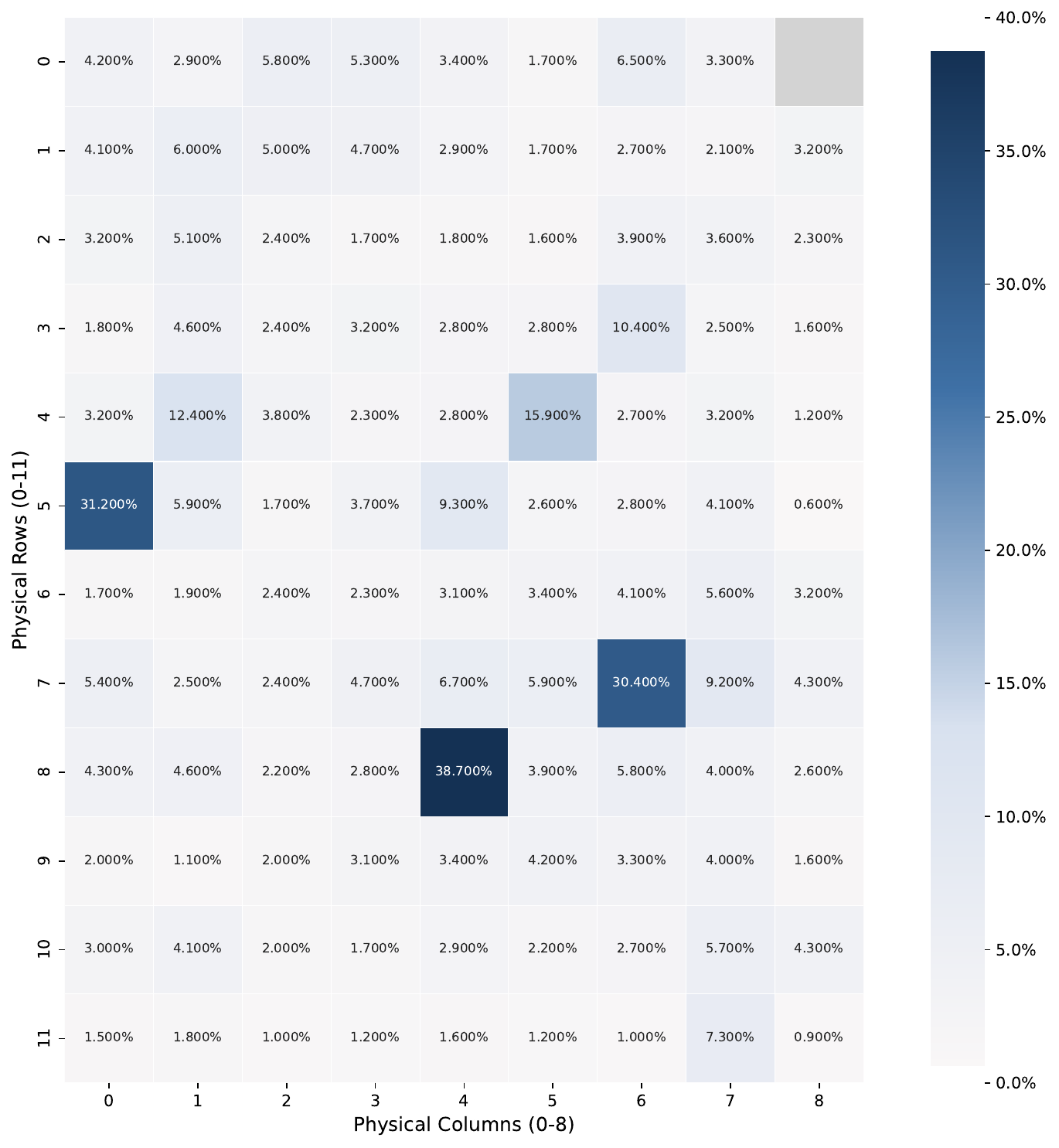}\hfill
\includegraphics[width=.43\textwidth]{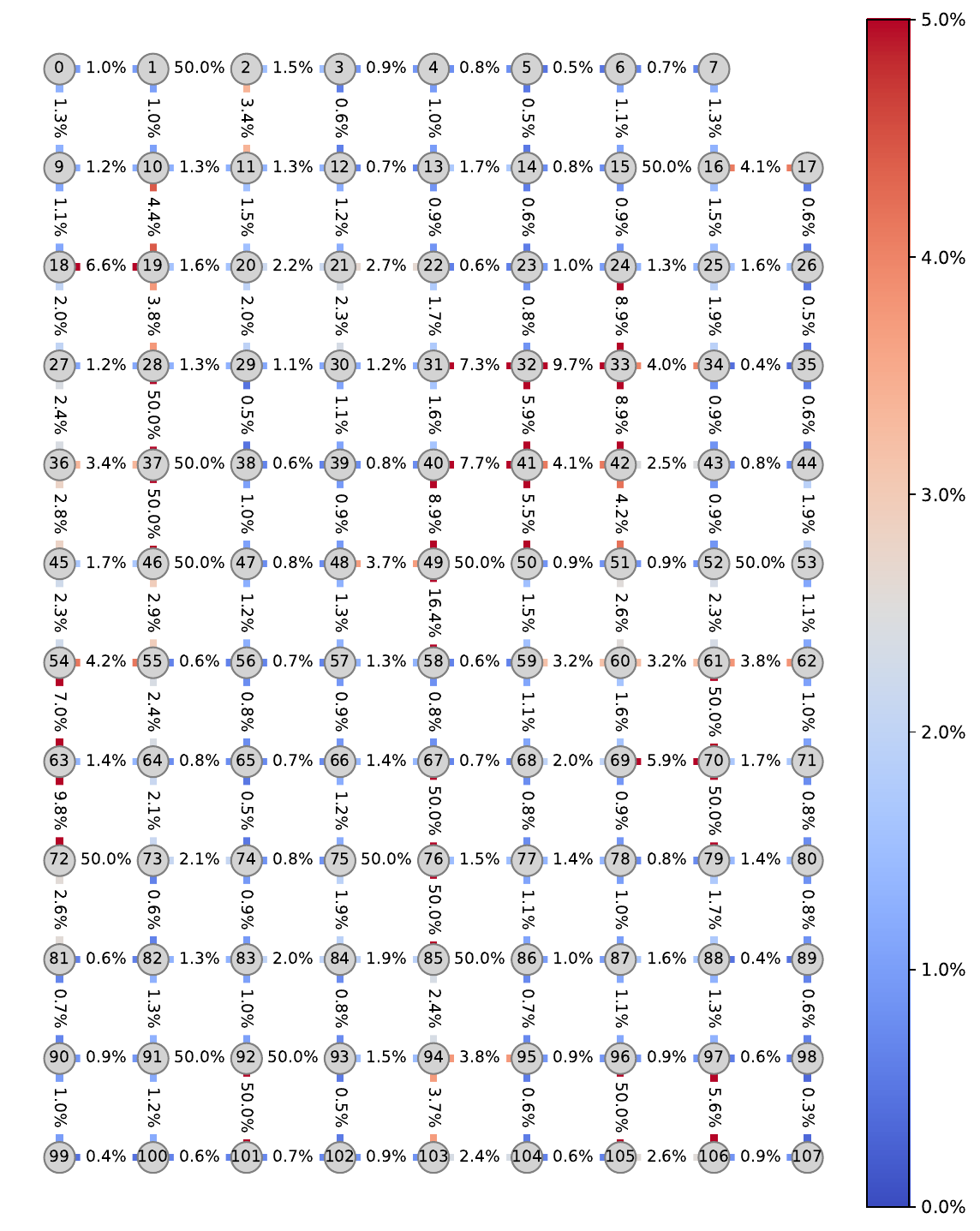}
\caption{Representative calibration maps of the Rigetti \texttt{Cepheus-1-108Q} processor
from a historical snapshot. Left: single-qubit readout error metrics; right: two-qubit CZ error metrics. Spatial variation motivates calibration-guided placement. These maps illustrate the calibration data available to the search, rather than a fixed noise model for every task.}\label{fig:calibration_maps}
\end{figure*}
Figure~\ref{fig:calibration_maps} illustrates the variation of the calibration quantities across the coupling graph. In particular, the quality of a physical path cannot be inferred simply from a device-wide median, and selecting only high-fidelity couplers need not minimize terminal logical error rates. The data qubits and ancillas have distinct roles in the terminal error model, and even two gates with the same average fidelity may have different relevant bit-flip components.

We model a superconducting quantum processor as an
undirected coupling graph $G=(V,E)$, where each vertex
$q\in V$ represents a physical qubit characterized by
its calibration metrics
$(T_1,T_2,f_{\rm RO},f_{\rm RB},f_{\rm SRB})$,
and each edge $(q_u,q_v)\in E$ represents a native
two-qubit coupler with error metric
$e_{\rm CZ}(q_u,q_v)=1-f_{\rm CZ}(q_u,q_v)$.

For a distance-$d$ bit-flip repetition code, the layout
mapping task embeds a linear chain of $2d-1$ physical
qubits onto $G$, alternating between data and ancilla
qubits.
Let $L=(q_1,\ldots,q_{2d-1})$ denote an ordered
physical layout, where the data and ancilla subsets
are defined as
$L_D=\{q_{2j-1}:1\leq j\leq d\}$ and
$L_A=\{q_{2j}:1\leq j\leq d-1\}$, respectively.
Let $\mathcal L$ denote the set of feasible layouts
satisfying the following constraints:
\begin{enumerate}
\item \textit{Distinct qubits:}
All physical qubits in $L$ are distinct, i.e.,
$q_i\ne q_j$ for all $i\ne j$.

\item \textit{Connectivity:}
Every consecutive pair satisfies
$(q_i,q_{i+1})\in E$ for $1\leq i\leq 2d-2$.

\item \textit{Coupler quality:}
Every utilized coupler satisfies
$e_{\rm CZ}(q_i,q_{i+1})\leq\tau_{2Q}$,
where $\tau_{2Q}$ is a prescribed cutoff used to
exclude couplers with poor calibration fidelities.
\end{enumerate}

The objective is to find a physical layout minimizing
the cost function $C(L)$ over $\mathcal L$:
 $L_{\rm opt}=\arg\min_{L\in\mathcal L}C(L).$
We define the cost function as
\begin{align}
 C(L)=&\ R\Bigg[
 \sum_{i=1}^{2d-2}
 \Big(W_{2Q}e_{\rm CZ}(q_i,q_{i+1})
 +c_{\rm bend}(q_{i+1}\mid q_{1:i})\Big)
 \nonumber\\
 &+\sum_{q\in L_A}W_{\rm RO}e_{\rm RO}(q)
 \nonumber\\
 &+\sum_{q\in L}
 \Big(W_{\rm RB}e_{\rm RB}(q)
 +W_{T_1}c_{T_1}(q)
 \nonumber\\
 &\qquad+W_{T_2}c_{T_2}(q)
 +W_{\rm XT}e_{\rm sense}(q)\Big)
 \Bigg]\nonumber\\
 &+\sum_{q\in L_D}W_{\rm RO}e_{\rm RO}(q),
 \label{eq:cost_function}
\end{align}
where $W_{2Q}$, $W_{\rm RO}$, $W_{\rm RB}$,
$W_{T_1}$, $W_{T_2}$, and $W_{\rm XT}$ are
nonnegative weighting coefficients, and
$q_{1:i}$ denotes the partial path $(q_1,\ldots,q_i)$.
The readout and isolated single-qubit RB error metrics
are defined as
$e_{\rm RO}(q)=1-f_{\rm RO}(q)$ and
$e_{\rm RB}(q)=1-f_{\rm RB}(q)$, respectively.

The factor $R$ assigns greater importance to the
per-block cost components as the number of
parity-check blocks increases.
The cost function also distinguishes between data
and ancilla qubits by assigning different readout
penalties.
The weighting coefficients determine the relative
importance of the calibration metrics and can be
adjusted for different experimental protocols.

To incorporate relaxation and dephasing times into
the cost function, we define the dimensionless
penalties
\begin{align}
 c_{T_1}(q)=&
 \max\left(0,1-\frac{T_1(q)}{T_{1,\rm ref}}\right),
 \nonumber\\
 c_{T_2}(q)=&
 \max\left(0,1-\frac{T_2(q)}{T_{2,\rm ref}}\right),
 \label{eq:coherence_cost}
\end{align}
where $T_{1,\rm ref}$ and $T_{2,\rm ref}$ are
prescribed reference values.
Qubits with coherence times below these reference
values incur additional penalties.
Above the reference values, no additional preference
is given to longer coherence times, allowing the
search to prioritize other calibration metrics.

To account for the fidelity degradation associated
with concurrent gate operations, we define
\begin{equation}\label{eq:crosstalk_sensitivity}
 e_{\rm sense}(q)=
 \max\left(0,f_{\rm RB}(q)-f_{\rm SRB}(q)\right).
\end{equation}
This quantity measures the positive difference
between isolated and simultaneous RB fidelities.
Using this difference rather than the full
simultaneous RB error $1-f_{\rm SRB}(q)$ avoids
counting the isolated RB error twice in
\eqref{eq:cost_function}.

In addition to the individual qubit metrics, we
introduce a geometric penalty to account for the
proximity of nonconsecutive qubits in the physical
layout.
As illustrated in Fig.~\ref{fig:chain_geometry},
a folded chain may introduce additional spatial
contacts between nonconsecutive qubits, such as
$(q_1,q_6)$ and $(q_2,q_5)$ in
Fig.~\ref{fig:chain_geometry}(b).
To discourage such contacts between qubits sensitive
to concurrent operations, we define a geometric
penalty based on the Manhattan distance.
Let $\mathrm{Pos}(q)=(x_q,y_q)\in\mathbb Z^2$
denote the grid coordinates of physical qubit $q$.
The Manhattan distance between two qubits is
\begin{equation}\label{eq:manhattan_distance}
 D_M(q_u,q_v)=
 |x_{q_u}-x_{q_v}|+|y_{q_u}-y_{q_v}|.
\end{equation}
When appending a candidate qubit $q$ to a partial
path $q_{1:i}$, we define
\begin{align}
 c_{\rm bend}(q\mid q_{1:i})=&\
 \alpha_{\rm bend}
 \max_{\substack{1\leq j<i:\\D_M(q_j,q)=1}}
 \Big\{e_{\rm sense}(q_j)
 +e_{\rm sense}(q)\Big\},
 \label{eq:bending_penalty}
\end{align}
where $\alpha_{\rm bend}\geq0$ is a tunable
coefficient and the maximum over an empty set
is defined as zero.

The immediate predecessor $q_i$ is excluded from
\eqref{eq:bending_penalty} to distinguish the required
chain connections from additional spatial contacts
between nonconsecutive qubits.
The penalty discourages folded layouts in which
qubits sensitive to concurrent operations are
placed close to each other.

If a candidate qubit is adjacent to multiple
nonconsecutive qubits in the current path, we use
the maximum of the corresponding penalties rather
than their sum.
This limits the influence of the geometric penalty
and avoids favoring nearly linear paths at the
expense of gate fidelities.
The coefficient $\alpha_{\rm bend}$ controls the
relative importance of this geometric preference.

\subsection{Beam Search for Physical Layout Selection}

The number of feasible physical layouts can grow
rapidly with the processor size and code distance.
To find low-cost layouts without enumerating all
feasible paths, we employ a beam search algorithm
with beam width $B$.

Starting from individual physical qubits, the
algorithm iteratively extends each retained partial
path to its coupled, unvisited neighbors.
Candidate extensions that violate the coupler
quality constraint are discarded.
The cost of each extended path is evaluated using
the corresponding partial sums in
\eqref{eq:cost_function}, with data and ancilla
assignments determined by the positions of the
qubits in the path.

At each step, only the $B$ lowest-cost partial
paths are retained for subsequent expansion.
The procedure continues until the paths reach
the required length of $2d-1$.
The lowest-cost complete path among the retained
candidates is selected as the physical layout.

\begin{algorithm}[!t]
\caption{Beam search for physical qubit layout selection}
\label{alg:layout_search}
\begin{algorithmic}[1]
\Require Coupling graph $G=(V,E)$, code distance $d$,
number of blocks $R$, beam width $B$,
coupler cutoff $\tau_{2Q}$
\Ensure Selected physical layout $\hat L$
\State $\mathcal P\gets\{(q):q\in V\}$
\For{$k=1,\ldots,2d-2$}
    \State $\mathcal P_{\rm new}\gets\emptyset$
    \ForAll{$L=(q_1,\ldots,q_k)\in\mathcal P$}
        \ForAll{$q\in V$ such that $(q_k,q)\in E$}
            \If{$q\notin L$ and
            $e_{\rm CZ}(q_k,q)\leq\tau_{2Q}$}
                \State $L'\gets(q_1,\ldots,q_k,q)$
                \State Evaluate the partial cost $C(L')$
                \State $\mathcal P_{\rm new}
                \gets\mathcal P_{\rm new}\cup\{L'\}$
            \EndIf
        \EndFor
    \EndFor
    \If{$\mathcal P_{\rm new}=\emptyset$}
        \State \Return No feasible layout found
    \EndIf
    \State Retain up to $B$ paths with the lowest
    costs in $\mathcal P_{\rm new}$ as $\mathcal P$
\EndFor
\State \Return
$\hat L\in\arg\min_{L\in\mathcal P}C(L)$
\end{algorithmic}
\end{algorithm}

Algorithm~\ref{alg:layout_search} summarizes the
layout search procedure.
Since candidate extensions can be evaluated
independently at each step, their cost evaluations
can be distributed across multiple HPC workers.
The beam width controls the tradeoff between
computational cost and the number of candidate
layouts explored.
Although the search does not guarantee global
optimality, it allows a large number of candidate
layouts to be evaluated without exhaustive
enumeration.

The weighting coefficients, reference coherence times, 
coupler cutoff, and beam width used in our experiments 
are specified in the following section.
Additional results on the search runtime and the
geometry of the selected layouts are provided in
Appendix~\ref{app:layout}.

\section{Experimental Results}\label{sec:evaluation}

\subsection{Experimental Setup}

We conduct experiments on the Rigetti
\texttt{Cepheus-1-108Q} processor through Amazon
Braket~\cite{AWSBraket}.
Repetition codes of distances $d=3,5,7,9$ are
implemented with $R=d$ parity-check blocks,
using circuit (c) in Fig.~\ref{fig:circuit}.
Physical qubit layouts are selected using the
beam search method described in
Section~\ref{sec:layout_search}.

For a known computational-basis input, the
parity-check circuit may be simplified by the
cloud compiler without changing the ideal
measurement outcomes.
Such simplification, however, removes the intended
gate workload.
We therefore use verbatim compilation and examine
the returned compiled Quil to verify the physical
qubit mapping, the number of CZ gates, and the
gate multiplicity on each edge of the selected
physical chain.

Among the 123 experimental task groups,
23 groups preserve the complete CZ workload,
67 groups contain no compiled CZ gates, and
33 groups lack compiled circuit records.
Our subsequent analysis focuses on the 23
workload-preserving groups, comprising a total
of 3,750,000 shots.

For each shot, the terminal measurement outcomes
of the data qubits are decoded using
\eqref{eq:majority}.
The resulting logical error flags agree with
those obtained using PyMatching~\cite{higgott21}
for all recorded shots.
Since the experiments prepare logical zero,
we report the conditional logical error
probability $P_{L,0}$.

\begin{figure*}[!t]
\centering\includegraphics[width=.92\textwidth]{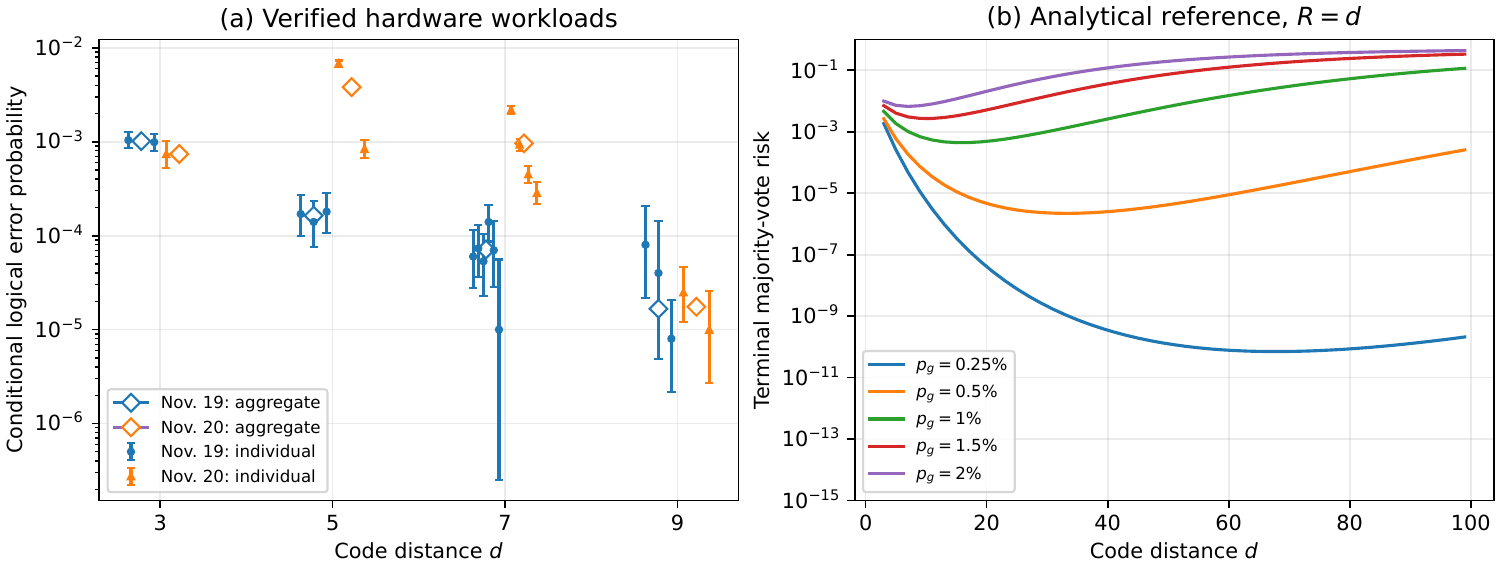}
\caption{Left: all 23 verified workload-preserving groups, with exact binomial 95\% intervals conditional on independent stationary shots within each group. Symbols are horizontally offset to separate the groups; date and distance aggregates are descriptive. Right: terminal LER under the homogeneous independent gate/readout model with $R=d$, $p_m=2\%$, and several $p_g$. The model curves are not fitted device predictions.}\label{fig:hardware}
\end{figure*}

\subsection{Terminal Logical Error Suppression}

Figure~\ref{fig:hardware} presents the measured
logical error rates of the 23 workload-preserving
experimental groups, together with the theoretical
results under the independent gate and readout
error model developed in Section~\ref{sec:theory}.
Table~\ref{tab:aggregates} summarizes the
experimental results by date and code distance.
The corresponding layout searches used weights
$W_{\mathrm{2Q}} = 0.60$,
$W_{\mathrm{RO}} = 0.20$,
$W_{\mathrm{XT}} = 0.20$,
$W_{\mathrm{RB}} = 0.15$,
$W_{T_1} = 0.05$, and
$W_{T_2} = 0.05$,
with reference coherence times
$T_{1,\mathrm{ref}} = 50\,\mu\mathrm{s}$ and
$T_{2,\mathrm{ref}} = 30\,\mu\mathrm{s}$,
coupler cutoff $\tau_{\mathrm{2Q}} = 50\%$,
and beam width $B = 2 \times 10^6$.

\begin{table}[!t]
\centering
\caption{Experimental logical error rates grouped
by date and code distance, with $R=d$.}
\label{tab:aggregates}
\begin{tabular}{ccrrr}
\toprule
Date & $d$ & Shots & Errors & $P_{L,0}$\\
\midrule
Nov. 19 & 3 & 200,000 & 203 & $1.015\times10^{-3}$\\
        & 5 & 300,000 & 49  & $1.633\times10^{-4}$\\
        & 7 & 800,000 & 57  & $7.125\times10^{-5}$\\
        & 9 & 600,000 & 10  & $1.667\times10^{-5}$\\
\midrule
Nov. 20 & 3 & 50,000  & 37  & $7.400\times10^{-4}$\\
        & 5 & 200,000 & 763 & $3.815\times10^{-3}$\\
        & 7 & 800,000 & 769 & $9.613\times10^{-4}$\\
        & 9 & 800,000 & 14  & $1.750\times10^{-5}$\\
\bottomrule
\end{tabular}
\end{table}

In the November 19 experiments, the aggregate
logical error rate decreases from
$1.015\times10^{-3}$ at $d=3$ to
$1.667\times10^{-5}$ at $d=9$, despite the
increasing number of physical qubits and CZ gates.
The November 20 experiments exhibit larger
variations at intermediate code distances,
indicating the importance of physical layout
selection.
Nevertheless, the distance-nine experiments
on both days achieve logical error rates
on the order of $10^{-5}$.

\begin{table}[!t]
\centering
\caption{Experimental results for $d=R=9$.
The independent predictions are obtained using
the measured data-qubit error probabilities.}
\label{tab:d9}
\begin{tabular}{lrrrr}
\toprule
Group & Shots & Errors & LER & Indep.\\
\midrule
Nov. 19 A     & 50,000  & 4  & $8.0$ & $2.56$\\
Nov. 19 B     & 50,000  & 2  & $4.0$ & $1.91$\\
Nov. 19 13:47 & 500,000 & 4  & $0.8$ & $0.245$\\
Nov. 20 13:38 & 400,000 & 10 & $2.5$ & $0.359$\\
Nov. 20 13:39 & 400,000 & 4  & $1.0$ & $0.106$\\
\bottomrule
\multicolumn{5}{l}{
\footnotesize Last two columns in units of $10^{-5}$.}
\end{tabular}
\end{table}

Each distance-nine circuit uses 17 physical
qubits and executes 144 CZ gates.
Table~\ref{tab:d9} summarizes the five
distance-nine experimental groups.
The two lowest measured logical error rates
are $8.0\times10^{-6}$ and $1.0\times10^{-5}$,
obtained from four logical errors in 500,000
and 400,000 shots, respectively.
The corresponding exact 95\% binomial confidence
intervals are $[2.18,20.48]\times10^{-6}$ and
$[2.72,25.60]\times10^{-6}$.
Across all five groups, 24 logical errors are
observed in 1,400,000 shots, yielding an
aggregate logical error rate of
$1.714\times10^{-5}$.

\subsection{Effect of Physical Qubit Layout}

\begin{figure}[!t]
\centering
\includegraphics[width=.47\columnwidth]
{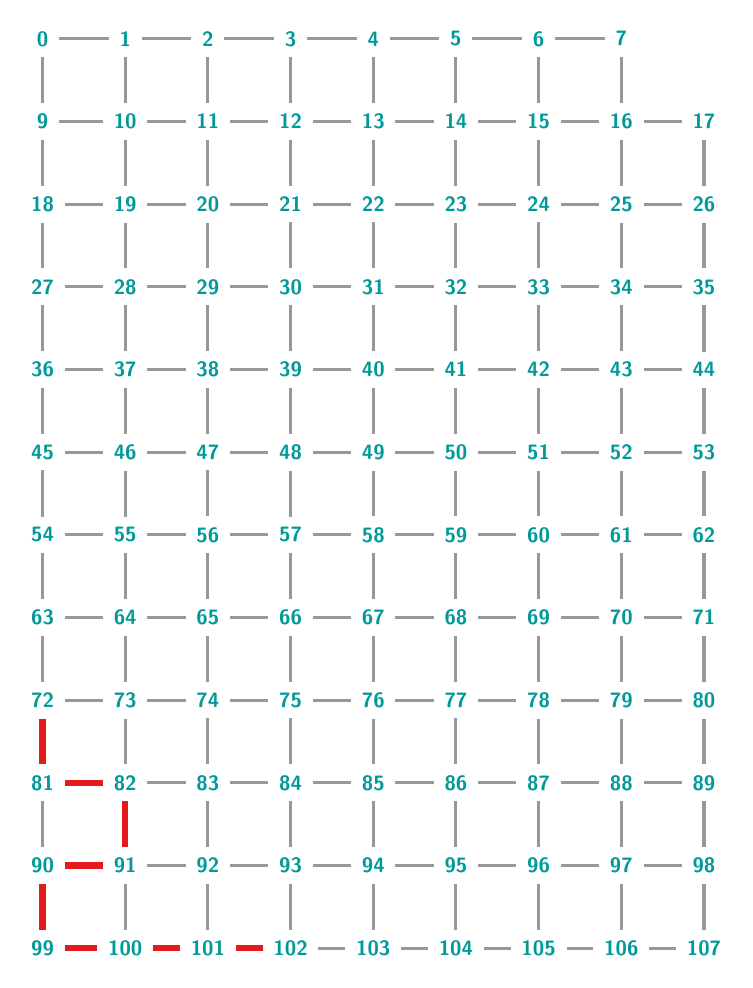}\hfill
\includegraphics[width=.47\columnwidth]
{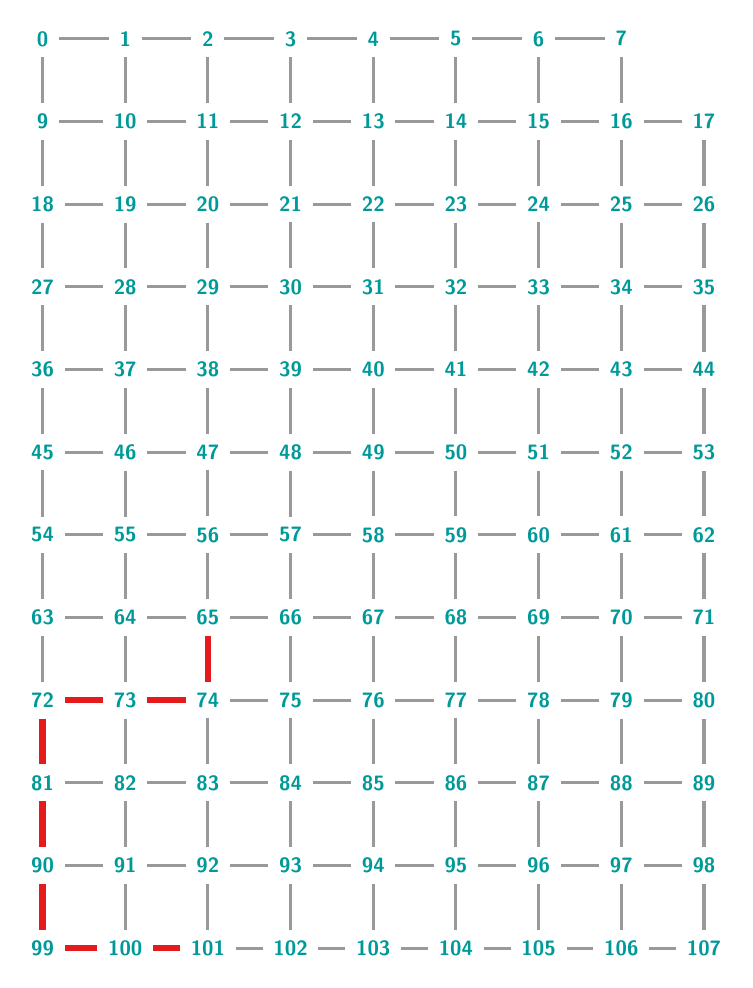}
\caption{Two physical layouts of a distance-five
repetition code on the Rigetti Cepheus-1-108Q
processor.
Left: Layout A with two nonconsecutive
nearest-neighbor contacts.
Right: Layout B without such contacts.}
\label{fig:layout}
\end{figure}

To illustrate the effect of physical layout
selection, we compare two distance-five
repetition-code layouts used in the November 20
experiments.
The two layouts, shown in Fig.~\ref{fig:layout},
are obtained using bending coefficients
$\alpha_{\rm bend}=0$ and
$\alpha_{\rm bend}=10$, respectively.

Layout A contains two nonconsecutive
nearest-neighbor contacts, $(100,91)$ and
$(90,81)$, whereas Layout B contains none.
Table~\ref{tab:layout_comparison} compares
the calibration metrics and measured logical
error rates of the two layouts.

\begin{table}[htbp]
\centering
\caption{Comparison of two distance-five
physical layouts.
The calibration metrics are averaged over
the corresponding qubits or couplers.}
\label{tab:layout_comparison}
\begin{tabular}{lrr}
\toprule
Metric & Layout A & Layout B\\
\midrule
$\alpha_{\rm bend}$     & 0      & 10\\
$T_1$ ($\mu$s)          & 35.79  & 35.81\\
$T_2$ ($\mu$s)          & 17.00  & 16.64\\
$f_{\rm RB}$ (\%)       & 99.875 & 99.839\\
$f_{\rm SRB}$ (\%)      & 99.769 & 99.761\\
$e_{\rm sense}$ (\%)    & 0.106  & 0.079\\
$f_{\rm RO}$ (\%)       & 98.000 & 97.800\\
$f_{\rm CZ}$ (\%)       & 99.106 & 99.226\\
Nonconsecutive contacts & 2      & 0\\
\midrule
Shots                   & 100,000 & 100,000\\
Logical errors          & 679     & 84\\
Logical error rate      & $6.79\times10^{-3}$
                        & $8.40\times10^{-4}$\\
\bottomrule
\end{tabular}
\end{table}

Although the two layouts have similar average
calibration metrics, their measured logical
error rates differ by approximately a factor
of eight.
Layout B has a higher average CZ fidelity
and a smaller average $e_{\rm sense}$,
despite its lower average readout fidelity.

These results illustrate the importance of
physical layout selection beyond the average
fidelities of individual circuit components.
The geometric penalty provides an additional
criterion for selecting physical chains.
Since the two layouts also differ in their
physical locations and component fidelities,
the observed improvement cannot be attributed
solely to the geometric penalty.

Additional comparisons of the selected layouts
with different bending coefficients across
four calibration snapshots are provided in
Appendix~\ref{app:layout}.

\subsection{Comparison with Independent Noise Models}

The theoretical analysis in
Section~\ref{sec:theory} characterizes the
terminal logical error probability in terms
of the data-qubit bit-flip probabilities.
We now compare the experimental results with
two independent noise models, using calibration
metrics and measured data-qubit error
probabilities, respectively.

For the calibration-based model, we convert
the reported average CZ fidelity $F_e$ of
each coupler $e$ into a two-qubit depolarizing
error probability
\begin{align}
 p_{g,e}=&\ \frac{5}{4}(1-F_e).
 \label{eq:calibration_conversion}
\end{align}
The terminal readout error probability of
each data qubit is set to its reported
readout infidelity.
By extending the analysis in
Section~\ref{sec:theory} to nonuniform
gate and readout error probabilities,
we obtain
\begin{align}
 q_j=&\ \frac{1}{2}\left[
 1-(1-2p_{m,j})
 \prod_{e\in\mathcal E_j}
 \left(1-\frac{16}{15}p_{g,e}\right)^R
 \right],
 \label{eq:heterogeneous}
\end{align}
where $p_{m,j}$ is the readout error probability
of data qubit $j$ and $\mathcal E_j$ is the set
of couplers incident to data qubit $j$ along
the selected physical chain.

Table~\ref{tab:d9_calibration} compares the
resulting model probabilities $q_j$ with
the measured bit-flip probabilities
$\widehat q_j$ for the Nov.~20 (13:39) group in
Table~\ref{tab:d9}.

\begin{table}[!t]
\centering
\caption{Calibration-based and measured
data-qubit error probabilities for the November 20 (13:39) experiment with $d=R=9$.
All fidelities and probabilities are
expressed in percentages.}
\label{tab:d9_calibration}
\small
\begin{tabular}{crrrr}
\toprule
Data & CZ fidelity & RO infid.
     & Model $q_j$ & Measured $\widehat q_j$\\
\midrule
97  & 99.18       & 3.50 & 7.91  & 6.61\\
95  & 99.21/96.74 & 2.50 & 21.07 & 1.24\\
93  & 96.83/99.22 & 2.40 & 20.64 & 2.23\\
101 & 99.38/99.33 & 0.30 & 7.48  & 1.67\\
99  & 99.50/99.01 & 1.10 & 9.16  & 5.25\\
81  & 98.60/99.11 & 0.90 & 12.80 & 2.14\\
83  & 98.44/98.47 & 2.80 & 17.52 & 2.28\\
65  & 99.58/99.07 & 2.50 & 9.64  & 1.43\\
75  & 98.44       & 3.40 & 11.42 & 1.58\\
\bottomrule
\end{tabular}
\end{table}

The calibration-based model predicts a
logical error probability of
$2.63\times10^{-3}$, whereas the measured
logical error rate is $1.0\times10^{-5}$.
In particular, the model substantially
overestimates the bit-flip probabilities
of several data qubits.

As discussed in Section~\ref{sec:theory},
only the bit-flip components of physical
errors affect terminal logical bit-flip
protection.
The discrepancy suggests that interpreting
the calibrated CZ infidelities as uniform
depolarizing errors may overestimate the
relevant bit-flip probabilities.
The reported average gate and readout
fidelities alone do not determine these
probabilities.

We next construct an independent noise
model directly from the measured terminal
outcomes.
Let $y_{kj}$ denote the measurement outcome
of data qubit $j$ in shot $k$.
For $N$ shots, the measured bit-flip
probability is
\begin{align}
 \widehat q_j=&\ \frac{1}{N}
 \sum_{k=1}^{N}y_{kj}.
 \label{eq:empirical_marginal}
\end{align}
Assuming independent data-qubit errors,
the corresponding error-weight distribution
is characterized by the generating function
\begin{equation}\label{eq:empirical_pgf}
 W_{\rm ind}(z)=
 \prod_{j=1}^{d}
 (1-\widehat q_j+\widehat q_j z).
\end{equation}

\begin{figure}[!t]
\centering
\includegraphics[width=\columnwidth]
{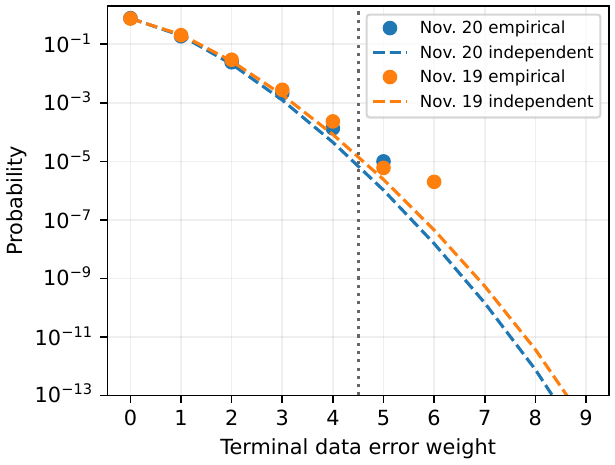}
\caption{Measured error-weight distributions
of the two lowest-LER distance-nine
experiments and the corresponding independent
Bernoulli distributions obtained using
the measured data-qubit error probabilities.
The vertical line separates correctable
error weights from logical failure events.}
\label{fig:weights}
\end{figure}

The logical error probabilities predicted
by this model are included in
Table~\ref{tab:d9}.
Figure~\ref{fig:weights} compares the
empirical error-weight distributions of
the two lowest-LER distance-nine experiments
with the corresponding independent
predictions.

For the two experiments, the independent
model predicts logical error probabilities
of $2.452\times10^{-6}$ and
$1.058\times10^{-6}$, respectively,
compared with the measured values of
$8.0\times10^{-6}$ and $1.0\times10^{-5}$.
Thus, even when the individual bit-flip
probabilities are obtained directly from
the experimental data, the independent
model underestimates the observed logical
error rates.
The heavier observed error-weight tails
suggest the presence of correlated errors
or temporal variations in the physical
error probabilities.

These comparisons highlight two distinct
aspects of physical noise characterization
for terminal logical error protection:
the relevant bit-flip components of
individual physical errors and the
statistical dependence among terminal
data-qubit errors.

\section{Discussion and Conclusion}\label{sec:discussion}

In this work, we have investigated terminal logical
bit-flip protection under repeated parity-check
gate operations without intermediate ancilla
measurements and resets.
For repetition codes, the reduced circuit preserves
the terminal data-error distribution under matched
local Pauli noise and retains the spatial
fault-correction radius.
The circuit reduction eliminates intermediate
measurements and their associated data-qubit idle
periods without changing the number of physical
qubits or entangling gates.

Although intermediate syndrome measurements
provide additional information for decoding,
the associated idle errors can offset this benefit.
Our numerical results show that, when the
measurement-induced idle error probability is
sufficiently large, terminal-only decoding can
achieve a lower logical error probability than
full-record MAP decoding.
This tradeoff is particularly relevant to
superconducting quantum processors, where
measurement durations can be substantially longer
than two-qubit gate durations.

Experiments on the Rigetti Cepheus-1-108Q processor
demonstrate terminal logical bit-flip error rates
of approximately $10^{-5}$ for a distance-nine
repetition code executing 144 CZ gates on 17
physical qubits.
The experimental results also illustrate the
importance of physical layout selection.
Furthermore, comparisons between calibration-based
noise models and measured error-weight distributions
highlight the importance of characterizing both
the bit-flip components of physical errors and
the statistical dependence among terminal
data-qubit errors.

The circuit reduction considered in this work also
extends to individual Pauli sectors of CSS codes.
By retaining only the parity-check interactions
associated with one sector, the same error propagation
argument preserves the terminal data-error distribution
under matched local Pauli noise and retains the
corresponding spatial fault-correction radius.
For example, a distance-$d$ rotated surface code
can retain a correction radius of $\lfloor(d-1)/2\rfloor$
while omitting $(R-1)(d^2-1)/2$ intermediate ancilla
measurements over $R$ parity-check blocks.
Investigating the tradeoff between temporal syndrome
information and measurement-induced idle errors
for such two-dimensional codes is a natural direction
for future work.

\section*{Acknowledgment}
The authors acknowledge the Quantum Technology Cloud Computing Center, NCKU, for providing quantum computing resources through Amazon Braket, and thank Chun-Yu Lin for supporting the cloud quantum computing experiments. 

C.-Y. Lai acknowledges support from the National Science and Technology Council, Taiwan, under Grants 113-2221-E-A49-114-MY3, 115-2119-M-A49-002, and 115-2923-E-A49-012-MY3, and from the Ministry of Education, Taiwan, through the Taiwan Centers of Excellence (TCE) Program.

\section*{Use of Generative AI}
Google Gemini was used to assist with programming and experimental implementation. OpenAI ChatGPT was used to assist with technical discussions, numerical analysis, figure preparation, and manuscript writing. The authors take full responsibility for the content and integrity of this work.

\bibliographystyle{IEEEtran}
\bibliography{references}

\appendices
\section{Offline Layout and Runtime Characterization}\label{app:layout}
\begin{table*}[htbp]
    \centering
    \caption{Offline layout comparison across four historical calibration snapshots (2026) of \texttt{Cepheus-1-108Q} for $d \in \{3, 5, 7, 9\}$ with the bending penalty disabled ($\alpha_{\mathrm{bend}}=0$) and enabled ($\alpha_{\mathrm{bend}}=1$), reporting the layout outcome and relative cost change $\Delta C$ in parentheses. ``Unchanged'' denotes an identical unfolded layout ($\Delta C = 0.00\%$). ``Retained'' denotes an identical folded physical layout (with $^*$ indicating reversed traversal order), where $\Delta C$ reflects the added bending penalty. ``Rerouted'' indicates a new unfolded layout (detailed in Table~\ref{tab:rerouted_layouts}).}
    \label{tab:multi_snapshot}
    \renewcommand{\arraystretch}{1.15}
    \begin{tabular*}{\textwidth}{@{\extracolsep{\fill}} l c c c c @{}}
        \toprule
        Snapshot & $d=3$ & $d=5$ & $d=7$ & $d=9$ \\
        \midrule
        Nov. 12 & Retained (+1.19\%) & Rerouted (+1.11\%) & Unchanged (0.00\%) & Unchanged (0.00\%) \\
        Nov. 18 & Retained (+0.80\%) & Rerouted (+0.38\%) & Retained$^*$ (+0.43\%) & Retained$^*$ (+1.24\%) \\
        Dec. 02 & Unchanged (0.00\%) & Retained (+0.31\%) & Rerouted (+0.03\%) & Retained (+0.73\%) \\
        Dec. 03 & Unchanged (0.00\%) & Unchanged (0.00\%) & Unchanged (0.00\%) & Rerouted (+0.18\%) \\
        \bottomrule
    \end{tabular*}
\end{table*}

\begin{table*}[htbp]
    \centering
\caption{Physical qubit chains for the four rerouted cases in Table~\ref{tab:multi_snapshot}, comparing layouts generated with the bending penalty disabled ($\alpha_{\mathrm{bend}}=0$) and enabled ($\alpha_{\mathrm{bend}}=1$). Nonconsecutive contacts indicate the number of non-consecutive qubit pairs along the 1D chain occupying physically adjacent lattice sites.}
    \label{tab:rerouted_layouts}
    \footnotesize
    \setlength{\tabcolsep}{3pt}
    \renewcommand{\arraystretch}{1.15}
    \begin{tabular*}{\textwidth}{@{\extracolsep{\fill}} l c c l c r r @{}}
        \toprule
        Snapshot & $d$ & $\alpha_{\mathrm{bend}}$ & Physical Qubit Chain & Nonconsecutive contacts & Cost ($C$) & $\Delta C$ \\
        \midrule
        \multirow{2}{*}{Nov. 12} & \multirow{2}{*}{5} & 0 & $[99, 100, 91, 90, 81, 82, 83, 74, 65]$ & 2 & 1.81749 & \multirow{2}{*}{+1.11\%} \\
                                &                    & 1 & $[65, 74, 83, 82, 81, 90, 99, 100, 101]$ & 0 & 1.83769 & \\
        \midrule
        \multirow{2}{*}{Nov. 18} & \multirow{2}{*}{5} & 0 & $[43, 34, 25, 16, 15, 14, 5, 6, 7]$ & 2 & 1.99093 & \multirow{2}{*}{+0.38\%} \\
                                &                    & 1 & $[43, 34, 25, 16, 7, 6, 5, 14, 23]$ & 0 & 1.99857 & \\
        \midrule
        \multirow{2}{*}{Dec. 02} & \multirow{2}{*}{7} & 0 & $[2, 3, 12, 13, 14, 15, 6, 7, 16, 25, 34, 43, 52]$ & 1 & 4.70114 & \multirow{2}{*}{+0.03\%} \\
                                &                    & 1 & $[89, 88, 97, 96, 95, 94, 103, 102, 101, 100, 99, 90, 81]$ & 0 & 4.70248 & \\
        \midrule
        \multirow{2}{*}{Dec. 03} & \multirow{2}{*}{9} & 0 & $[93, 102, 101, 100, 99, 90, 81, 82, 83, 74, 65, 66, 57, 56, 55, 64, 63]$ & 2 & 8.09850 & \multirow{2}{*}{+0.18\%} \\
                                &                    & 1 & $[66, 65, 74, 83, 82, 81, 90, 99, 100, 101, 102, 93, 94, 95, 96, 97, 88]$ & 0 & 8.11272 & \\
        \bottomrule
    \end{tabular*}
\end{table*}

\begin{table*}[htbp]
    \centering
    \caption{Single-layout weighted beam search runtime ($B = 2 \times 10^6$) on the 108-qubit \texttt{Cepheus-1-108Q} lattice, comparing a local laptop (Intel Core Ultra 7 255H, 16 CPU cores, 2.00\,GHz base, 32\,GB RAM) against a single \texttt{hm112} compute node on the \texttt{Forerunner I} HPC cluster (dual Intel Xeon Platinum 8480+, 112 CPU cores, 336\,GB allocated RAM) with the bending penalty disabled ($\alpha_{\mathrm{bend}}=0$) and enabled ($\alpha_{\mathrm{bend}}=1$). Values in parentheses in the first column denote the total number of physical qubits ($2d-1$).}
    \label{tab:search_runtime}
    \renewcommand{\arraystretch}{1.15}
    \begin{tabular*}{\textwidth}{@{\extracolsep{\fill}} c r r r r r r @{}}
        \toprule
        Code Distance & \multicolumn{2}{c}{Laptop Runtime (s)} & \multicolumn{2}{c}{HPC Runtime (s)} & \multicolumn{2}{c}{Speedup} \\
        \cmidrule(lr){2-3} \cmidrule(lr){4-5} \cmidrule(lr){6-7}
        $d$ ($2d-1$) & $\alpha_{\mathrm{bend}}=0$ & $\alpha_{\mathrm{bend}}=1$ & $\alpha_{\mathrm{bend}}=0$ & $\alpha_{\mathrm{bend}}=1$ & $\alpha_{\mathrm{bend}}=0$ & $\alpha_{\mathrm{bend}}=1$ \\
        \midrule
        3 (5)  & 0.65   & 0.62   & 0.16  & 0.17  & $4.06\times$ & $3.65\times$ \\
        5 (9)  & 1.26   & 1.28   & 0.51  & 0.51  & $2.47\times$ & $2.51\times$ \\
        7 (13) & 35.80  & 44.81  & 12.35 & 12.30 & $2.90\times$ & $3.64\times$ \\
        9 (17) & 266.51 & 274.44 & 38.86 & 38.97 & $6.86\times$ & $7.04\times$ \\
        \bottomrule
    \end{tabular*}
\end{table*}

Tables~\ref{tab:multi_snapshot}--\ref{tab:search_runtime}
summarize the offline layout optimization results
and search runtimes.
These results characterize the selected layouts
and the computational cost of the search.
The effect of layout selection on the logical
error rate is evaluated separately using QPU
experiments.

\section{Experimental Data}
\label{app:inventory}

Table~\ref{tab:verified_inventory} summarizes
the individual QPU experiments included in
our analysis.
The corresponding physical qubit layouts,
measurement statistics, and logical error
counts are provided in the supplementary data.
We exclude experiments in which the compiler
eliminated the intended CZ workload or for
which the compiled circuits are unavailable.
While the baseline layout-search parameters followed
Section~\ref{sec:evaluation}, the bending coefficient $\alpha_{\mathrm{bend}}$
varied across runs during data collection.

\begin{table*}[htbp]
\centering\caption{All 23 verified task groups; $R=d$. Mode A/B denotes the two interleaved configurations. All compiled CZ counts equal $2d(d-1)$, and no decoded error flag differs from the archived decoder.}\label{tab:verified_inventory}
\small\begin{tabular}{ccclrrrr}\toprule
Date & Submission time & $d$ & Mode & CZ & Shots & Errors & LER\\\midrule
Nov. 19 & 13:31:15 & 3 & Manual & 12 & 100,000 & 104 & $1.040\times10^{-3}$ \\
Nov. 19 & 13:35:11 & 3 & Manual & 12 & 100,000 & 99 & $9.900\times10^{-4}$ \\
Nov. 20 & 13:40:47 & 3 & Manual & 12 & 50,000 & 37 & $7.400\times10^{-4}$ \\
Nov. 19 & 13:58:03 & 5 & Interleaved A & 40 & 100,000 & 17 & $1.700\times10^{-4}$ \\
Nov. 19 & 13:58:03 & 5 & Interleaved B & 40 & 100,000 & 14 & $1.400\times10^{-4}$ \\
Nov. 19 & 13:30:27 & 5 & Manual & 40 & 100,000 & 18 & $1.800\times10^{-4}$ \\
Nov. 20 & 07:31:59 & 5 & Manual & 40 & 100,000 & 679 & $6.790\times10^{-3}$ \\
Nov. 20 & 07:32:36 & 5 & Manual & 40 & 100,000 & 84 & $8.400\times10^{-4}$ \\
Nov. 19 & 14:06:03 & 7 & Interleaved A & 84 & 150,000 & 9 & $6.000\times10^{-5}$ \\
Nov. 19 & 14:11:42 & 7 & Interleaved A & 84 & 150,000 & 11 & $7.333\times10^{-5}$ \\
Nov. 19 & 14:06:03 & 7 & Interleaved B & 84 & 150,000 & 8 & $5.333\times10^{-5}$ \\
Nov. 19 & 14:11:42 & 7 & Interleaved B & 84 & 150,000 & 21 & $1.400\times10^{-4}$ \\
Nov. 19 & 13:22:33 & 7 & Manual & 84 & 100,000 & 7 & $7.000\times10^{-5}$ \\
Nov. 19 & 13:24:58 & 7 & Manual & 84 & 100,000 & 1 & $1.000\times10^{-5}$ \\
Nov. 20 & 07:37:20 & 7 & Manual & 84 & 200,000 & 435 & $2.175\times10^{-3}$ \\
Nov. 20 & 07:37:48 & 7 & Manual & 84 & 200,000 & 187 & $9.350\times10^{-4}$ \\
Nov. 20 & 13:19:50 & 7 & Manual & 84 & 200,000 & 90 & $4.500\times10^{-4}$ \\
Nov. 20 & 13:20:30 & 7 & Manual & 84 & 200,000 & 57 & $2.850\times10^{-4}$ \\
Nov. 19 & 13:50:34 & 9 & Interleaved A & 144 & 50,000 & 4 & $8.000\times10^{-5}$ \\
Nov. 19 & 13:50:34 & 9 & Interleaved B & 144 & 50,000 & 2 & $4.000\times10^{-5}$ \\
Nov. 20 & 13:38:42 & 9 & Manual & 144 & 400,000 & 10 & $2.500\times10^{-5}$ \\
Nov. 20 & 13:39:24 & 9 & Manual & 144 & 400,000 & 4 & $1.000\times10^{-5}$ \\
Nov. 19 & 13:47:39 & 9 & Manual & 144 & 500,000 & 4 & $8.000\times10^{-6}$ \\
\bottomrule\end{tabular}
\end{table*}

\end{document}